\documentclass[11pt]{article}

\usepackage[a4paper,margin=1in]{geometry}
\usepackage{amsmath,amssymb,amsthm}
\usepackage{mathtools}
\usepackage{bm}
\usepackage{enumitem}
\usepackage{microtype}
\usepackage{graphicx}
\usepackage{booktabs}
\graphicspath{{figures/}}
\usepackage[numbers,sort&compress]{natbib}
\usepackage[colorlinks=true,linkcolor=black,citecolor=black,urlcolor=black]{hyperref}

\title{Estimation of Internodal Connectivity from Seizure Progression}
\author{Gerald K. Cooray\thanks{Correspondence: \href{mailto:gerald.cooray@ki.se}{gerald.cooray@ki.se}}\\[1ex]
  \small Karolinska Institutet, Stockholm, Sweden\\
  \small UCL Great Ormond Street Institute of Child Health, University College London, London, UK\\
  \small Great Ormond Street Hospital for Children NHS Foundation Trust, London, UK}
\date{\today}

\begin{document}
\maketitle

\begin{abstract}
Stereo-EEG (sEEG) is used to map the epileptic network before epilepsy surgery, but
clinical analysis usually stops at the seizure onset zone (SOZ), and the network through
which seizures spread is rarely described. We estimate the directed connectivity
between sEEG channels from the way seizures propagate across them. Each channel is 
assigned, second by second, one of three
states (baseline, seizure or postictal), and the states evolve as a Markov chain in which
the transition probabilities of each channel depend on the previous states of all
channels through directed Potts couplings. The couplings of a channel with itself
describe its excitability and persistence, and the couplings between channels the drive
from one channel to another. In simulated
networks of up to $40$ channels, the SOZ was identified from about $10$ seizures when
there was a single onset zone and from about $40$ when there were three, and true
connections were distinguished from absent ones with a ROC AUC of at least $0.97$ at
$80$ seizures. Weak links between separate networks were the hardest to recover: a
Bayesian inversion found all six such links in a three-network model only with $500$
seizures, far more than an sEEG investigation usually records. Applied to $7$--$19$
hand-marked seizures from each of three patients, with feed-forward couplings, the
method traced seizure spread from the onset regions in reasonable agreement with
clinical sEEG findings.
\end{abstract}

\section{Introduction}
\label{sec:intro}

Epilepsy is one of the most common serious neurological disorders, with a point
prevalence of active epilepsy of about $6.4$ per $1000$ persons and an incidence of about
$61$ per $100\,000$ person-years~\citep{fiest2017}. About two-thirds of patients become
seizure free on antiseizure medication, but the remaining third continue to have
seizures despite treatment~\citep{kwan2000,chen2018}. Epilepsy is considered drug
resistant when adequate trials of two tolerated and appropriately chosen medications have
failed to achieve sustained seizure freedom~\citep{kwan2010}. For these patients, surgery
that removes or disconnects the brain regions generating the seizures can reduce or stop
them, and in randomised trials in temporal lobe epilepsy surgery was clearly superior to
continued medical treatment~\citep{wiebe2001,engel2012}.

Surgery requires the epileptic network to be mapped first~\citep{rosenow2001}. When
non-invasive investigations cannot localise it precisely enough, intracranial recordings
are used, most often stereo-EEG (sEEG)~\citep{cardinale2013,isnard2018}. Several electrode
shafts, each carrying a row of contacts, are implanted to cover the regions where seizures
are thought to start, spread and end. The sampling is nevertheless sparse, since only a
small fraction of the brain lies close to a contact. In clinical practice enough seizures
are recorded to establish which contacts are involved first, and these define the
seizure onset zone (SOZ), which is usually the region resected. Analysis therefore
concentrates on where seizures start, and the wider network recruited later in the
seizure is rarely mapped. Yet only about half of patients remain seizure free five to ten
years after surgery~\citep{detisi2011}. A fuller map of how seizures spread could help
explain these failures and guide what to resect. It is also relevant to patients who are
not candidates for resection and are treated with neuromodulation, such as vagus nerve
stimulation, deep brain stimulation of the thalamic nuclei or responsive
neurostimulation~\citep{fisher2010,morrell2011,ryvlin2021}, where the target is often a
node of the network rather than the onset zone itself.

Focal epilepsies are increasingly understood as disorders of brain
networks~\citep{spencer2002,kramer2012,bartolomei2017}, and two broad approaches have been
used to describe these networks from recordings. The first estimates functional
connectivity between channels, which changes markedly during
seizures~\citep{bartolomei2008,khambhati2015,burns2014}. Such measures are statistical
dependencies between signals and mix direct with indirect interactions, so they do not
by themselves identify which region drives which~\citep{fristonFunctionalEffectiveConnectivity2011}. The second uses
dynamic models of the propagation itself. Neural mass models describe the activity of
local populations and, when coupled, the recruitment of one region by
another~\citep{wendling2002,proix2014,cooray2016,cooray2024sn}. Partial differential and
integro-differential (neural field) equations describe seizures as activity spreading
across the cortical sheet~\citep{martinet2017,cooray2024field,cooray2026}. Whole-brain
models in The Virtual Brain combine such local dynamics with each patient's structural
connectivity from diffusion imaging, and predict how seizures
propagate~\citep{jirsa2014,jirsa2017,proix2017}. These models are detailed and carry many
parameters, and their connectivity is usually taken from imaging rather than estimated
from the recorded seizures. At the other extreme, coupled hidden Markov models assign each
EEG channel a latent baseline or seizure state and follow its spread, but with the
coupling between channels fixed in advance~\citep{craley2020}. What is missing is a model
simple enough that the directed coupling between channels can be estimated from the small
number of seizures recorded in a typical sEEG investigation.

Here we estimate this directed connectivity directly from the way seizures progress
across the sEEG channels. We take a coarse view of the recordings, in which each channel
is, at each second, in one of three states: baseline, seizure or postictal. The states
evolve as a Markov chain in which the transition probabilities of each channel depend on
the previous states of all channels through directed Potts couplings. The couplings of a
channel with itself describe its excitability and how long it remains in seizure or
postictal activity, and the couplings between channels describe the drive of one channel
on another, so a single fitted model gives both the SOZ and the directions in which
seizures spread. The model is a multi-state, kinetic form of the pairwise maximum-entropy
models used to infer interactions in neural populations and
proteins~\citep{schneidman2006,roudi2011,ekeberg2013,nguyen2017}. Its couplings are
estimated by maximum likelihood, a convex problem that separates into one multinomial
logistic regression per channel.

Section~\ref{sec:model} defines the model and Section~\ref{sec:estimation} its
estimation, and Section~\ref{sec:bayes} extends the estimate to a posterior distribution of
the couplings. Section~\ref{sec:simulation} tests, on simulated networks, how many seizures
are needed to recover the SOZ and the couplings. Section~\ref{sec:empirical} applies the
method to hand-marked seizures from three patients, with the couplings restricted to
feed-forward propagation, since the available seizures are too few to constrain the full
model.

\section{Discrete Seizure Propagation Model}
\label{sec:model}

The epilpetic network is sparsly sampled using sEEG
electrode contacts and the sampled netwrok is modelled using the following assumptions.

\begin{enumerate}
  \item Cortical activity is represented as a network of $N$ interconnected nodes,
        where each node $i$ corresponds to a bipolar sEEG electrode channel.
  \item The network is sampled at regular intervals $n = 1, 2, \dots$ of length
        $\Delta t$.
  \item At each sampling instant every channel occupies one of three states,
        \begin{equation}
          s_{i}^{n} \in \mathcal{S} = \{ \sigma_b, \sigma_s, \sigma_p \},
        \end{equation}
        corresponding to baseline ($\sigma_b$), seizure ($\sigma_s$) and postictal
        ($\sigma_p$) activity. The network configuration is
        $\bm{s}^{n} = \left( s_{1}^{n}, \dots, s_{N}^{n} \right)$.
  \item The dynamics are Markovian: the state of channel $i$ at step $n$ depends
        only on the configuration at step $n-1$.
  \item Channels update synchronously and are conditionally independent given the
        previous configuration,
        \begin{equation}
          P\!\left( \bm{s}^{n} \,\middle|\, \bm{s}^{n-1} \right)
            = \prod_{i=1}^{N} P\!\left( s_{i}^{n} \,\middle|\, \bm{s}^{n-1} \right).
          \label{eq:factorisation}
        \end{equation}
\end{enumerate}

\subsection*{Couplings and local fields}

The interaction is a directed Potts coupling, \cite{wu1982}
\begin{equation}
  W^{sr}_{ij}, \qquad s, r \in \mathcal{S}, \qquad i, j \in \{1, \dots, N\},
\end{equation}
read as the contribution to the drive of channel $i$ towards state $s$ when
channel $j$ currently occupies state $r$. The coupling is not symmetric,
$W^{sr}_{ij} \neq W^{rs}_{ji}$ in general, since propagation between contacts is
directed. The diagonal terms $W^{sr}_{ii}$ carry the persistence of channel $i$ in
its own state.

The local field driving channel $i$ towards state $s$ is
\begin{equation}
  h_{i}^{s}\!\left( \bm{s}^{n-1} \right)
    = \theta_{i}^{s} + \sum_{j=1}^{N} W^{s\,s_{j}^{n-1}}_{ij}
    = \theta_{i}^{s} + \sum_{j=1}^{N} \sum_{r \in \mathcal{S}}
      W^{sr}_{ij}\, \delta_{s_{j}^{n-1},\, r},
  \label{eq:field}
\end{equation}
where $\theta_{i}^{s}$ is a per-channel bias, setting the intrinsic propensity of
channel $i$ for state $s$.

\subsection*{Update rule}

The state of each channel is drawn from a softmax over the three local fields,
\begin{equation}
  P\!\left( s_{i}^{n} = s \,\middle|\, \bm{s}^{n-1} \right)
    = \frac{\exp\!\left( h_{i}^{s} / T \right)}
           {\displaystyle\sum_{s' \in \mathcal{S}} \exp\!\left( h_{i}^{s'} / T \right)},
  \qquad s \in \mathcal{S},
  \label{eq:softmax}
\end{equation}
with $T > 0$ a temperature controlling how deterministic the dynamics are: as
$T \to 0$ the channel moves to the state of largest field, and as $T \to \infty$
the three states become equiprobable. Writing $Z_{i} = \sum_{s'} \exp(h_{i}^{s'}/T)$
for the channel-specific partition function, the transition kernel of the chain is
\begin{equation}
  P\!\left( \bm{s}^{n} \,\middle|\, \bm{s}^{n-1} \right)
    = \prod_{i=1}^{N} \frac{1}{Z_{i}}
      \exp\!\left( \frac{h_{i}^{s_{i}^{n}}\!\left( \bm{s}^{n-1} \right)}{T} \right).
\end{equation}
We write $\Gamma$ for the softmax, understood as a map $\mathbb{R}^{3} \to \Delta^{2}$,
where $\Delta^{2}$ is the probability simplex, whose components each depend on the whole
argument,
\begin{equation}
  \Gamma_{s}(\vec{h})
    = \frac{\exp\!\left( h^{s} / T \right)}
           {\displaystyle\sum_{s' \in \mathcal{S}} \exp\!\left( h^{s'} / T \right)},
  \qquad
  \Gamma(\vec{h})
    = \left( \Gamma_{\sigma_b}(\vec{h}), \Gamma_{\sigma_s}(\vec{h}),
             \Gamma_{\sigma_p}(\vec{h}) \right).
  \label{eq:gamma}
\end{equation}
The field vector $\vec{h}_{i}(\bm{s}) = \left( h_{i}^{\sigma_b}, h_{i}^{\sigma_s},
h_{i}^{\sigma_p} \right)$ obtained from \eqref{eq:field} is unconstrained in
$\mathbb{R}^{3}$; it is its image under $\Gamma$ that lies in $\Delta^{2}$.

The parameters of \eqref{eq:field}--\eqref{eq:softmax} are redundant in two ways.
First, the softmax is unchanged when all three fields of a channel are shifted by a
common constant. Second, since each channel occupies exactly one state at every step, any
part of $W^{sr}_{ij}$ that does not depend on the source state $r$ acts as a constant and
cannot be distinguished from the bias $\theta_{i}^{s}$. We remove both redundancies by
fixing a gauge: the baseline state $\sigma_b$ is taken as the reference for both the
source and the target state, and the bias is absorbed into the diagonal blocks,
\begin{equation}
  W^{s\sigma_b}_{ij} = 0 \quad \forall\, i \neq j,
  \qquad
  W^{\sigma_b r}_{ij} = 0 \quad \forall\, i, j,
  \qquad
  \theta_{i}^{s} = 0 \quad \forall\, i,
  \label{eq:gauge}
\end{equation}
which leaves $4$ free parameters in each off-diagonal block, $W^{sr}_{ij}$ with
$s, r \in \{\sigma_s, \sigma_p\}$, and $6$ in each diagonal block, $W^{sr}_{ii}$ with
$s \in \{\sigma_s, \sigma_p\}$ and $r \in \mathcal{S}$. 

The diagonal block
is the log-odds transition matrix of channel $i$ when the rest of the network is
at baseline,
\begin{equation}
  \begin{gathered}
    P\left( s_{i}^{n} = s \mid s_{i}^{n-1} = r, \;
            s_{j}^{n-1} = \sigma_b \;\, \forall\, j \neq i \right)
      = \Gamma_{s}\!\left( W^{\cdot r}_{ii} \right),
    \qquad
    W^{\sigma_b\sigma_b}_{ii} = 0, \\
    W^{\sigma_s\sigma_b}_{ii}
      = T \log \frac{P\left( s_{i}^{n} = \sigma_s \mid \bm{s}^{n-1} = (\sigma_b, \ldots, \sigma_b) \right)}
                    {P\left( s_{i}^{n} = \sigma_b \mid \bm{s}^{n-1} = (\sigma_b, \ldots, \sigma_b) \right)}.
  \end{gathered}
  \label{eq:bias_rest}
\end{equation}
The source-baseline column $W^{s\sigma_b}_{ii}$ is the intrinsic propensity of
channel $i$, with $W^{\sigma_s\sigma_b}_{ii}$ the log-odds of spontaneous seizure onset;
the remaining columns $W^{s\sigma_s}_{ii}$, $W^{s\sigma_p}_{ii}$ are the state-dependent
persistence. An off-diagonal block $W_{ij}$ is the drive that channel $j$ exerts on
channel $i$ while $j$ is in seizure ($r = \sigma_s$) or postictal ($r = \sigma_p$)
activity. Note that a channel without epileptic connections still has a non-zero
diagonal block, with $W^{\sigma_s\sigma_b}_{ii}$ strongly negative.

\section{Estimation of the Couplings}
\label{sec:estimation}

\subsection*{Observed configurations}

The configuration space is $\Omega = \mathcal{S}^{N}$, with $|\Omega| = 3^{N}$.
\begin{equation}
  \Omega' \subseteq \Omega
\end{equation}
denote the set of configurations actually observed as an input state, and let
$n_{\bm{s}}$ be the number of times $\bm{s} \in \Omega'$ occurs at some step $n-1$,
with $M = \sum_{\bm{s} \in \Omega'} n_{\bm{s}}$ the total number of observed
transitions. For each such $\bm{s}$ and each channel $i$ the data give an empirical
target
\begin{equation}
  y_{i}^{s_0}(\bm{s})
    = \frac{1}{n_{\bm{s}}}
      \left| \left\{ n : \bm{s}^{\,n-1} = \bm{s}, \; s_{i}^{n} = s_0 \right\} \right|,
  \qquad
  \vec{y}_{i}(\bm{s}) \in \Delta^{2},
  \label{eq:targets}
\end{equation}
with $\Delta^{2}$ the simplex of \eqref{eq:gamma}.

We do \emph{not} assign targets to $\bm{s} \notin \Omega'$. The parametric form of
\eqref{eq:field} already extrapolates: $W$ and $\theta$ carry $O(N^{2})$ entries
and each observed transition constrains them additively, so predictions at unseen
configurations follow from the fitted couplings. 

\subsection*{Residuals}

The per-channel residual and its collection over channels are
\begin{equation}
  \begin{aligned}
    \vec{\phi}_{i}(\bm{s}) &= \vec{y}_{i}(\bm{s})
                              - \Gamma\!\left( \vec{h}_{i}(\bm{s}) \right)
                            \in \mathbb{R}^{3}, \\
    \Phi(\bm{s}) &= \left( \vec{\phi}_{1}(\bm{s}), \dots,
                           \vec{\phi}_{N}(\bm{s}) \right)
                  \in \mathbb{R}^{3 \times N}.
  \end{aligned}
  \label{eq:residual}
\end{equation}

\subsection*{Objective}

We minimise the count-weighted cross-entropy,
\begin{equation}
  \mathcal{L}(W, \theta)
    = - \sum_{\bm{s} \in \Omega'} n_{\bm{s}} \sum_{i=1}^{N}
        \sum_{s \in \mathcal{S}}
        y_{i}^{s}(\bm{s}) \log \Gamma_{s}\!\left( \vec{h}_{i}(\bm{s}) \right)
      \; + \; \lambda R(W),
  \label{eq:objective}
\end{equation}
which up to an additive constant is the negative log-likelihood of the observed
sequence under \eqref{eq:factorisation}, and is convex in $(W, \theta)$ for fixed
$T$. Here $R$ is a regulariser on the couplings only, for instance
$R(W) = \sum_{i \neq j} \| W_{ij} \|_{F}$ for a group-sparse selection of edges;
the diagonal blocks, which carry the bias in the gauge \eqref{eq:gauge}, are left
unpenalised.

\subsection*{Gradient}

For a distribution-valued target the derivative of the cross-entropy with respect
to the fields is exactly the residual \eqref{eq:residual},
\begin{equation}
  \frac{\partial \mathcal{L}}{\partial \vec{h}_{i}(\bm{s})}
    = - \frac{n_{\bm{s}}}{T} \, \vec{\phi}_{i}(\bm{s}),
\end{equation}
and since $\partial h_{i}^{s} / \partial W^{s'r}_{ij}
= \delta_{s s'} \delta_{s_{j}, r}$,
\begin{equation}
  \begin{aligned}
    \frac{\partial \mathcal{L}}{\partial W^{sr}_{ij}}
      &= - \frac{1}{T} \sum_{\bm{s} \in \Omega'}
           n_{\bm{s}} \, \phi_{i}^{s}(\bm{s}) \, \delta_{s_{j}, r}
         \; + \; \lambda \frac{\partial R}{\partial W^{sr}_{ij}}, \\
    \frac{\partial \mathcal{L}}{\partial \theta_{i}^{s}}
      &= - \frac{1}{T} \sum_{\bm{s} \in \Omega'}
           n_{\bm{s}} \, \phi_{i}^{s}(\bm{s}).
  \end{aligned}
\end{equation}
The coupling gradient is therefore the residual of channel $i$ accumulated only
over those configurations in which channel $j$ occupied state $r$.

\subsection*{Descent}

Gradient descent with learning rate $\eta > 0$ proceeds as
\begin{equation}
  \begin{aligned}
    W^{(t+1)} &= \Pi \!\left( W^{(t)}
                  - \eta \, \nabla_{W} \mathcal{L}\big|_{W^{(t)}} \right), \\
    \theta^{(t+1)} &= \Pi \!\left( \theta^{(t)}
                      - \eta \, \nabla_{\theta} \mathcal{L}
                        \big|_{\theta^{(t)}} \right),
  \end{aligned}
\end{equation}
where $\Pi$ projects back onto the gauge \eqref{eq:gauge} by setting
$W^{s\sigma_b}_{ij}$ ($i \neq j$), $W^{\sigma_b r}_{ij}$ and $\theta_{i}^{s}$ to zero,
i.e.\ the optimisation is carried out over the free parameters only. 

\subsection*{Decomposition over target channels}

Since the channels update independently given the previous configuration
\eqref{eq:factorisation}, the field $\vec{h}_{i}$ of channel $i$ depends only on
the incoming blocks $W_{i\cdot} = (W_{i1}, \ldots, W_{iN})$, and the objective
\eqref{eq:objective} separates over target channels,
\begin{equation}
  \mathcal{L}(W) = \sum_{i=1}^{N} \mathcal{L}_{i}(W_{i\cdot}),
  \qquad
  \mathcal{L}_{i}(W_{i\cdot})
    = - \sum_{\bm{s} \in \Omega'} n_{\bm{s}} \sum_{s \in \mathcal{S}}
        y_{i}^{s}(\bm{s}) \log \Gamma_{s}\!\left( \vec{h}_{i}(\bm{s}) \right)
      + \lambda \sum_{j \neq i} \| W_{ij} \|_{F}.
  \label{eq:decomposition}
\end{equation}
The gauge \eqref{eq:gauge} constrains each block separately, and the regulariser is
a sum over blocks, so both separate in the same way. Minimising
$\mathcal{L}$ is therefore exactly equivalent to minimising the $N$ functions
$\mathcal{L}_{i}$ independently. Each $\mathcal{L}_{i}$ is a convex, count-weighted
three-class multinomial logistic regression of the next state of channel $i$ on
the one-hot encoded previous configuration of all channels, with
$\mathcal{O}(N)$ free parameters, rather than one problem with $\mathcal{O}(N^2)$
parameters. The $N$ problems can be solved in parallel, are better conditioned than
the joint problem, and grow only linearly in number with the size of the implant.

The decomposition is over target channels only. Every sub-problem retains all
channels as potential sources; restricting the sources to a subset, for instance a
single electrode shaft, is not equivalent, since the drive from an omitted channel
is then attributed to observed channels that are correlated with it.

\paragraph{Channels without ictal activity.}
An exception are channels that remain at baseline throughout the recordings,
$s_{k}^{n} = \sigma_b$ for all $n$. Such a channel can be removed before the
inversion without altering any other block of $W$. As a source, it contributes
$W^{s\sigma_b}_{ik} = 0$ to every other field by the gauge \eqref{eq:gauge}, and its
remaining outgoing entries $W^{s\sigma_s}_{ik}$, $W^{s\sigma_p}_{ik}$ are never
multiplied by a non-zero indicator, so they are not constrained by the data and
remain at zero. As a target, its problem $\mathcal{L}_{k}$ is independent of the
others by \eqref{eq:decomposition}. The estimates $W_{ij}$, $i, j \neq k$, are
therefore identical with and without channel $k$. What is lost is the incoming row
$W_{k\cdot}$, i.e.\ the low excitability of channel $k$ and the absence of
recruitment by its seizing neighbours. This is not needed to estimate the epileptic
network, but it is needed if the fitted model is used to predict the behaviour of
channel $k$, for instance after a resection. The condition is strict: a channel that
enters postictal activity without seizure activity is not silent, since it acts on
its neighbours through $W^{s\sigma_p}_{ik}$. Since uninvolved contacts typically make
up a large part of an sEEG implant, the cost of the inversion then scales with the
number of involved channels rather than with the total number of contacts.

\section{Bayesian Estimation of the Couplings}
\label{sec:bayes}

The point estimate of Section~\ref{sec:estimation} gives a single network but no measure of
how well each coupling is determined by the data. We therefore also approximate the
posterior distribution of the couplings by variational Bayes. The derivations are given
in Appendix~\ref{app:bayes}.

\subsection*{Effect of the prior}

Each free coupling is given a Gaussian prior,
$W^{sr}_{ij} \sim \mathcal{N}\big( \mu^{sr}_{0,ij}, (\lambda^{sr}_{0,ij})^{2} \big)$, with the
entries fixed by the gauge~\eqref{eq:gauge} set to zero. Given the previous configuration
$\bm{s}^{n-1}$, each field~\eqref{eq:field} is then a sum of independent Gaussians, and the
two log-odds of channel $i$ relative to baseline,
$\bm{x}_{i} = \big( h_{i}^{\sigma_s}, h_{i}^{\sigma_p} \big)/T$, are Gaussian with mean and
variance
\begin{equation}
  \bar{h}_{i}^{s} = \sum_{j=1}^{N} \mu^{s\, s_{j}^{n-1}}_{ij},
  \qquad
  \left( \nu_{i}^{s} \right)^{2} = \sum_{j=1}^{N} \left( \lambda^{s\, s_{j}^{n-1}}_{ij} \right)^{2},
  \label{eq:bayes_field_moments}
\end{equation}
both set by the couplings of the source states that are occupied. The transition
probabilities $\bm{p}_{i} = \Gamma(\vec{h}_{i})$ are therefore themselves random and follow a
logistic-normal distribution on the simplex~\citep{aitchison1980}. A precise prior
concentrates them on the softmax of the mean field, $\Gamma(\bar{h}_{i})$, whereas a broad
prior spreads them towards the vertices, that is, towards nearly deterministic transitions
(Figure~\ref{fig:logistic_normal}).

\subsection*{Variational posterior}

The posterior of each row of couplings, collected in a vector $\bm{w}_{i}$ of the
$D = 4(N-1) + 6$ free entries, is approximated by a Gaussian
$q(\bm{w}_{i}) = \mathcal{N}(\bm{\mu}_{i}, \bm{C}_{i})$, found by minimising the variational
free energy
\begin{equation}
  \mathcal{F}
    = - \sum_{\bm{s} \in \Omega'} n_{\bm{s}} \sum_{i=1}^{N} \sum_{s \in \mathcal{S}}
        y_{i}^{s}(\bm{s})\,
        \mathbb{E}_{q}\!\left[ \log \Gamma_{s}\!\left( \vec{h}_{i}(\bm{s}) \right) \right]
      + \sum_{i=1}^{N} \operatorname{KL}\!\left[ q(\bm{w}_{i}) \,\middle\|\, p_{0}(\bm{w}_{i}) \right].
  \label{eq:bayes_free_energy}
\end{equation}
The first term is the cross-entropy~\eqref{eq:objective} averaged over the posterior.
Its gradient with respect to the means is the residual~\eqref{eq:residual}, with the
softmax of the field replaced by its expectation under the logistic-normal distribution,
plus the prior term $\bm{C}_{0,i}^{-1}(\bm{\mu}_{i} - \bm{\mu}_{0,i})$. Setting the gradient
with respect to the covariance to zero gives a closed-form update,
\begin{equation}
  \bm{C}_{i}^{-1}
    = \bm{C}_{0,i}^{-1}
      + \frac{1}{T^{2}} \sum_{\bm{s} \in \Omega'} n_{\bm{s}}\,
        \bm{A}_{i}(\bm{s})^{\top}\, \mathbb{E}_{q}\!\left[ \bm{H}_{i}(\bm{s}) \right] \bm{A}_{i}(\bm{s}),
  \label{eq:bayes_precision}
\end{equation}
where $\bm{A}_{i}(\bm{s})$ selects the couplings whose source state is occupied in $\bm{s}$
and $\bm{H}_{i}$ is the covariance of the multinomial outcome of channel $i$. The posterior
precision is the prior precision plus the information in the data, so the posterior
variance of every coupling, and of every combination of couplings, is at most its prior
value. The expectations are two-dimensional integrals and are computed by Gauss--Hermite
quadrature, and the rows decouple as for the point estimate~\eqref{eq:decomposition}. In
the limit of vanishing posterior variance the mean update reduces to the gradient of the
point estimate with the prior acting as the ridge penalty.

We compare two forms of $q$. The factorised (mean-field) posterior treats every coupling as
independent and keeps only the diagonal of~\eqref{eq:bayes_precision}. Its variances are
the conditional variances $1/[\bm{C}_{i}^{-1}]_{kk}$, which are smaller than the marginal
variances $[\bm{C}_{i}]_{kk}$ of the full-covariance posterior whenever a coupling shares its
data with others. The difference matters most for channels that are recruited together:
the data then fix the sum of their drives on a common target but not how it is shared,
which the full posterior reports as a negative correlation and the factorised posterior
misses, assigning each coupling a small variance as if both were identified.

\section{Simulation}
\label{sec:simulation}

To test whether the couplings and the seizure onset zone (SOZ) can be recovered, we
simulated seizures from known networks and fitted the model of
Section~\ref{sec:estimation} to the simulated recordings. Four ground-truth networks were used: three
single feed-forward networks with $N = 10$, $20$ and $40$ channels, and a network of
$N = 40$ channels split into three separate sub-networks. All simulations use $T = 1$,
and all parameters are given directly in the reference gauge~\eqref{eq:gauge}.

\subsection*{Channel dynamics}

Every channel has the same diagonal block, apart from its resting onset log-odds.
With rows $s = \sigma_s, \sigma_p$ and columns $r = \sigma_b, \sigma_s, \sigma_p$, a channel in
the SOZ has (\citet{craley2020} use a similar three-state model for scalp EEG)
\begin{equation}
  W_{ii} =
  \begin{pmatrix}
    \rho_{\mathrm{SOZ}} & 4 & -7 \\
    -10 & 1 & 0
  \end{pmatrix},
  \label{eq:sim_soz}
\end{equation}
and a channel outside the SOZ has
\begin{equation}
  W_{ii} =
  \begin{pmatrix}
    \rho_{o} & 0.5 & -10.5 \\
    \min(-10,\, \rho_{o} - 1.5) & 1 & 0
  \end{pmatrix}.
  \label{eq:sim_other}
\end{equation}
The $\sigma_b$ column sets the resting propensity, the $\sigma_s$ column the persistence of
seizure activity, and the $\sigma_p$ column the postictal state, which returns to baseline
or persists but never re-enters seizure. SOZ channels sustain seizure activity
($W_{ii}^{\sigma_s\sigma_s} = 4$), while recruited channels hold it only weakly
($W_{ii}^{\sigma_s\sigma_s} = 0.5$). Outside the SOZ the move from baseline to the postictal
state is kept $1.5$ below the move to seizure, so that recruited channels pass through
$\sigma_s$ before entering $\sigma_p$.

The resting onset log-odds of the SOZ is $\rho_{\mathrm{SOZ}} = -5$ for a single network.
With several networks it is $\rho_{\mathrm{SOZ}} = -8$, which keeps onsets rare enough
that seizures in different networks do not overlap by chance. The resting log-odds of
the remaining channels is chosen so that a fixed share $q = 0.11$ of spontaneous onsets
arises outside the SOZ, whatever the size of the network,
\begin{equation}
  \rho_{o} = \rho_{\mathrm{SOZ}}
    + \log\frac{n_{\mathrm{SOZ}}\, q}{(1-q)\, n_{o}},
  \label{eq:sim_rest}
\end{equation}
where $n_{\mathrm{SOZ}}$ and $n_{o}$ are the numbers of SOZ and other channels.
Larger networks therefore have less excitable non-SOZ channels
(Table~\ref{tab:sim_networks}).

\subsection*{Couplings}

A directed edge $j \to i$ is present when $A_{ij} = 1$. Only a seizing source drives
its target: the only non-zero entries of an off-diagonal block are
\begin{equation}
  W_{ij}^{\sigma_s\sigma_s} = W_{ij}^{\sigma_p\sigma_s} = 2c_{ij}, \qquad
  c_{ij} = 3\left(1 + \tfrac{1}{2} u_{ij}\right) + \tfrac{1}{2} b,
  \qquad u_{ij} \sim \mathcal{U}(0,1).
  \label{eq:sim_edge}
\end{equation}
A seizing neighbour therefore pushes the target equally towards $\sigma_s$ and $\sigma_p$
and away from $\sigma_b$. It recruits channels at baseline but does not prolong seizure
activity in a channel that is already seizing. Lowering $\rho_o$ in larger networks
would also make recruitment harder. The boost
$b = \rho_{\mathrm{ref}} - \rho_{o}$, where $\rho_{\mathrm{ref}} = -8.48$ is the
non-SOZ resting log-odds of the $N = 10$ network, compensates for this, so that a
single seizing neighbour recruits a channel with the same probability whatever $N$.
The boost is applied only to edges into non-SOZ channels.

\subsection*{Network topologies}

\paragraph{Feed-forward networks, $N = 10, 20, 40$.}
Channels $0$ and $1$ form the SOZ and are connected to each other in both directions.
Every later channel $k$ receives edges from two channels chosen at random among
$0, \dots, k-1$. Seizures therefore start in the SOZ and spread forward through the
network, and there are no edges back into the SOZ.

\paragraph{Three networks, $N = 40$.}
The channels are split into three consecutive groups of $14$, $13$ and $13$ channels.
Each group is a feed-forward network as above, with its own two-channel SOZ, so there
are six SOZ channels in total. The networks are joined by one weak cross-link in each
direction between every pair, between randomly chosen non-SOZ channels: six cross-links
with fixed strength $c = 4.25$. This strength was tuned so that about $10\%$ of
seizures spread beyond the network in which they start.

\begin{table}[htbp]
  \centering
  \caption{Ground-truth networks. $\rho_{\mathrm{SOZ}}$ and $\rho_{o}$ are the resting
  onset log-odds of SOZ and other channels. Seizure length and the number of channels
  recruited are medians over 200 simulated single-seizure recordings.}
  \label{tab:sim_networks}
  \begin{tabular}{lrrrrrrr}
    \toprule
    network & $N$ & SOZ & edges & $\rho_{\mathrm{SOZ}}$ & $\rho_{o}$ & length (steps) & channels recruited \\
    \midrule
    feed-forward          & 10 & 2 & 18  & $-5$ & $-8.48$  & 25 & 8  \\
    feed-forward          & 20 & 2 & 38  & $-5$ & $-9.29$  & 25 & 15 \\
    feed-forward          & 40 & 2 & 78  & $-5$ & $-10.04$ & 25 & 21 \\
    three networks        & 40 & 6 & 80  & $-8$ & $-11.83$ & 24 & 9  \\
    \bottomrule
  \end{tabular}
\end{table}

\subsection*{Implementation and code availability}

All computations were carried out in Python~3.11. The model, the simulation of seizure
recordings and the estimation of the couplings are implemented with NumPy~(2.3), and
the per-channel optimisation uses the L-BFGS-B routine of SciPy~(1.16). The independent
sub-problems over target channels and the repeated simulations are run in parallel with
joblib~(1.5), and figures were produced with Matplotlib~(3.10). For the sEEG recordings,
contact localisation additionally used MNE-Python~(1.11), NiBabel~(5.3) and
pandas~(2.3). The scripts that simulate the recordings and estimate the couplings, and
that reproduce the simulation results of this section, are available at
\url{https://github.com/geraldcooray/Internodal_Connectivity_Seizure_Progression}.

\subsection*{Simulated recordings}

Each recording starts with every channel at baseline. While the whole network is at
baseline the transition probabilities do not change, so the number of further baseline
steps is geometric and is drawn directly. The first configuration that leaves baseline
is then drawn from the one-step law, conditioned on not being all $\sigma_b$. This makes
long interictal stretches with rare spontaneous onsets cheap to simulate exactly. The
chain then runs until the first channel enters $\sigma_s$ (seizure onset), and on until
every channel is back at $\sigma_b$. Each recording therefore contains exactly one
seizure.

For the example recordings in the figures, $20$ seizures were simulated from each
network and each recording was continued for $150$ steps after onset.

\subsection*{Estimation and sample size}

The number of seizures needed was studied by simulating data sets of
$n \in \{1, 5, 10, 20, 40, 80\}$ single-seizure recordings, with $50$ independent data
sets for each $n$. Each data set was fitted by L-BFGS, split by target
channel~\eqref{eq:decomposition}. A Gaussian prior with precision $0.1$ was placed on
the off-diagonal blocks and a weaker prior with precision $0.01$ on the diagonal blocks.
With equal priors, shrinking strong couplings pushes the recruitment of a channel into
its own excitability $W_{ii}^{\sigma_s\sigma_b}$ and blurs the ranking of the SOZ. Channels
that never left baseline were removed before the fit, as described in Section~\ref{sec:estimation}.
Each fit was scored in three ways.
\begin{enumerate}
  \item \emph{Estimation error:} the relative error
        $\|W_{\mathrm{fit}} - W_{\mathrm{true}}\|_F / \|W_{\mathrm{true}}\|_F$, over
        all of $W$ and separately over the diagonal and off-diagonal blocks.
  \item \emph{SOZ identification:} the SOZ counts as identified when the
        $n_{\mathrm{SOZ}}$ channels with the largest fitted onset log-odds
        $W_{ii}^{\sigma_s\sigma_b}$ are exactly the SOZ. This is compared with simply counting
        which channel enters $\sigma_s$ first in each seizure.
  \item \emph{Edge recovery:} the ROC AUC of the block norms $\|W_{ij}\|_F$, $i \ne j$,
        for true edges against non-edges.
\end{enumerate}
Table~\ref{tab:sim_results} summarises the results.

\begin{table}[htbp]
  \centering
  \caption{Recovery against the number of seizures $n$ (means over $50$ data sets).
  Err: relative error of all of $W$. SOZ: probability that the model ranks exactly the
  SOZ channels on top, with the first-onset count in brackets. AUC: ROC AUC of
  $\|W_{ij}\|_F$ for true edges against non-edges.}
  \label{tab:sim_results}
  \footnotesize
  \setlength{\tabcolsep}{4pt}
  \begin{tabular}{l l rrrrrr}
    \toprule
    network & & $n=1$ & $5$ & $10$ & $20$ & $40$ & $80$ \\
    \midrule
    feed-forward, $N=10$   & Err & 0.76 & 0.57 & 0.52 & 0.44 & 0.36 & 0.28 \\
                           & SOZ & 0.36 (0.10) & 0.86 (0.78) & 1.00 (0.94) & 1.00 (1.00) & 1.00 (1.00) & 1.00 (1.00) \\
                           & AUC & 0.76 & 0.91 & 0.96 & 0.99 & 1.00 & 1.00 \\
    \addlinespace
    feed-forward, $N=20$   & Err & 0.82 & 0.66 & 0.62 & 0.60 & 0.54 & 0.41 \\
                           & SOZ & 0.18 (0.00) & 0.90 (0.74) & 0.98 (0.94) & 1.00 (1.00) & 1.00 (1.00) & 1.00 (1.00) \\
                           & AUC & 0.71 & 0.87 & 0.91 & 0.96 & 0.99 & 1.00 \\
    \addlinespace
    feed-forward, $N=40$   & Err & 0.88 & 0.74 & 0.69 & 0.66 & 0.67 & 0.64 \\
                           & SOZ & 0.30 (0.06) & 0.92 (0.78) & 1.00 (0.98) & 1.00 (1.00) & 1.00 (1.00) & 1.00 (1.00) \\
                           & AUC & 0.66 & 0.83 & 0.89 & 0.94 & 0.98 & 1.00 \\
    \addlinespace
    three networks, $N=40$ & Err & 0.93 & 0.79 & 0.70 & 0.63 & 0.57 & 0.52 \\
                           & SOZ & 0.00 (0.00) & 0.00 (0.00) & 0.04 (0.08) & 0.28 (0.38) & 0.86 (0.90) & 1.00 (1.00) \\
                           & AUC & 0.60 & 0.74 & 0.85 & 0.92 & 0.95 & 0.97 \\
    \bottomrule
  \end{tabular}
\end{table}

In the single feed-forward networks the SOZ is found from $10$ seizures onwards, and
from few seizures the model identifies it more often than counting first onsets. The
diagonal blocks are recovered much better than the off-diagonal ones, whose error is
larger and grows with $N$. Edge recovery nevertheless reaches $\mathrm{AUC} = 1.00$ by $80$
seizures for $N = 10$, $20$ and $40$. In the three-network model each seizure starts in only one of the SOZs, so
every SOZ must be observed separately. About $40$ seizures are then needed before all
SOZ channels are ranked on top, and the model performs about as well as counting first
onsets. The weak links between networks are recruited rarely and are the hardest edges
to recover: their AUC stays below chance up to $40$ seizures and reaches $0.68$ at $80$.
With more data they are recovered as well. In a further $50$ data sets each of $100$ and
$200$ seizures, the cross-link AUC was $0.67$ and $0.89$, the overall edge AUC $0.97$
and $0.99$, and the relative error of $W$ fell to $0.50$ and $0.42$
(Figure~\ref{fig:N40_3_maps_long}).

\begin{figure}[p]
  \centering
  \includegraphics[width=0.9\textwidth]{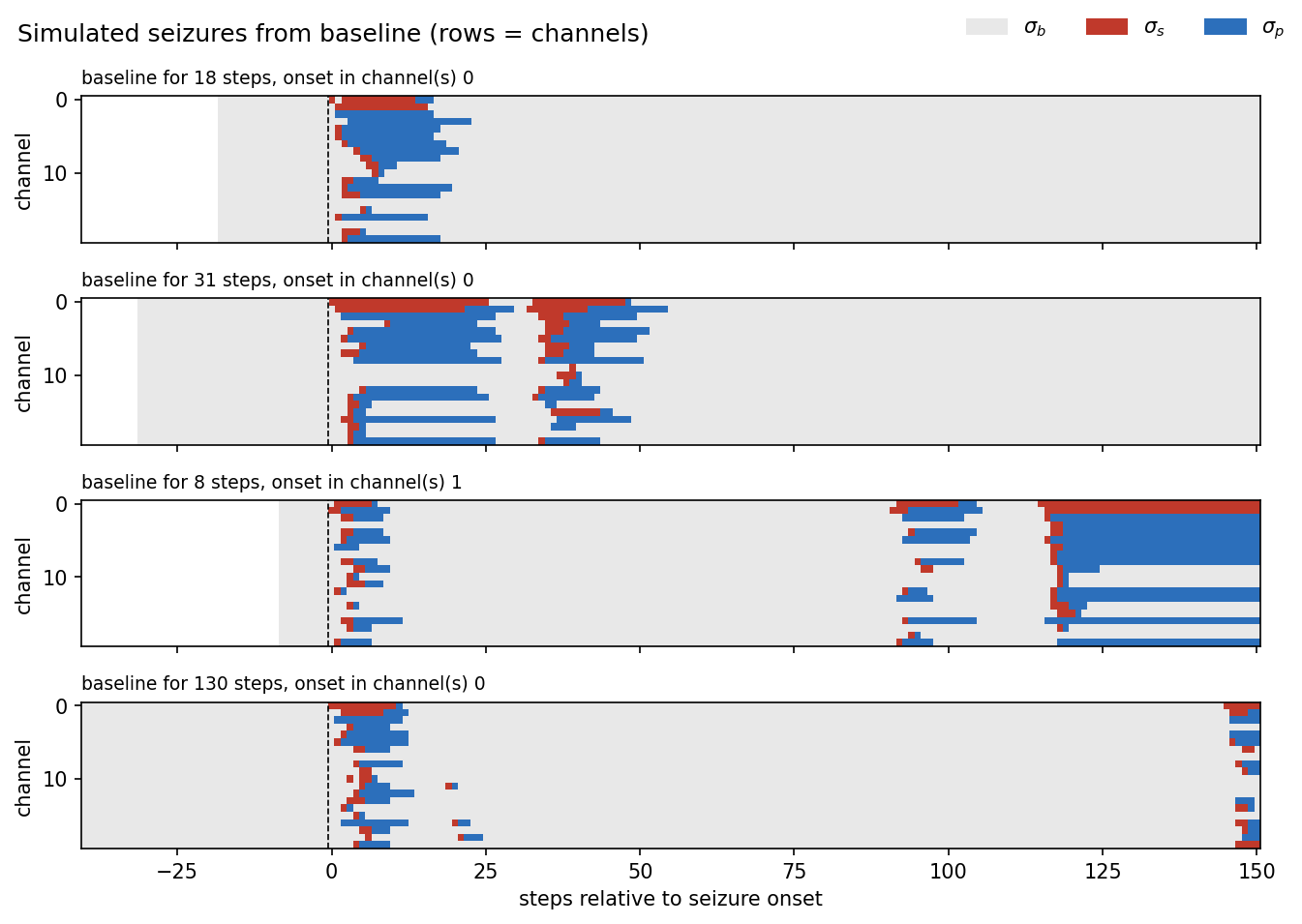}
  \caption{Feed-forward network, $N = 20$. Four simulated recordings aligned to
  seizure onset (dashed line), showing up to 40 steps of preceding baseline. Rows are
  channels; grey is baseline ($\sigma_b$), red seizure ($\sigma_s$) and blue postictal
  ($\sigma_p$). Seizures start in the SOZ (channels 0--1) and spread forward through the
  network.}
  \label{fig:N20_rasters}
\end{figure}

\begin{figure}[p]
  \centering
  \includegraphics[width=\textwidth]{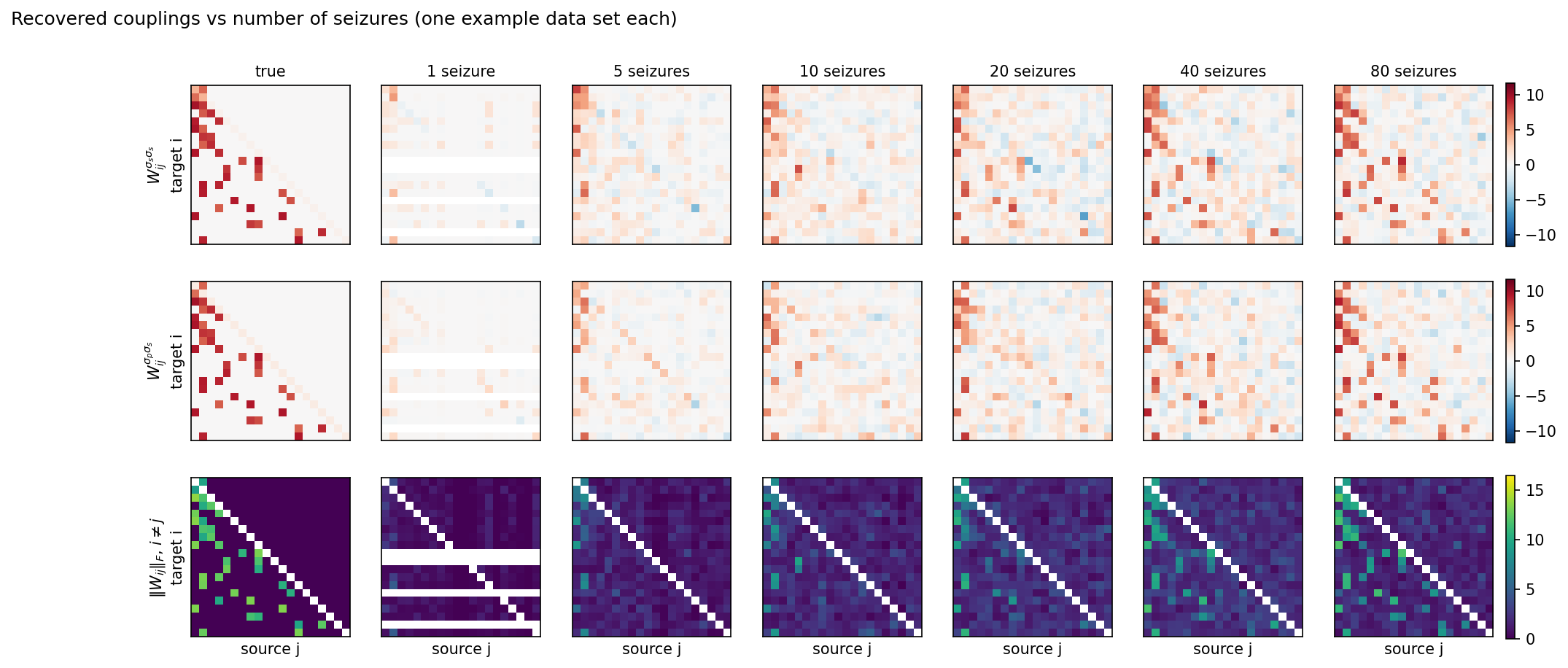}
  \caption{Feed-forward network, $N = 20$. True couplings (left column) and one fitted
  example for each number of seizures. Rows: $W_{ij}^{\sigma_s\sigma_s}$,
  $W_{ij}^{\sigma_p\sigma_s}$ and the off-diagonal block norms $\|W_{ij}\|_F$ (rows are
  targets $i$, columns sources $j$). White rows are channels that never left baseline
  and were removed before the fit.}
  \label{fig:N20_maps}
\end{figure}

Figures~\ref{fig:N20_rasters} and~\ref{fig:N20_maps} show example recordings and the
recovered couplings for the feed-forward network with $N = 20$. The recovery curves for
this network, and the corresponding figures for the feed-forward network with $N = 40$ and
the network of three sub-networks, are given in Appendix~\ref{app:simulation}.

\subsection*{Bayesian inversion}

The Bayesian inversion of Section~\ref{sec:bayes} was applied to $50$ seizures from the
feed-forward network and from the network of three sub-networks, both with $N = 40$. The
prior had mean zero for every free coupling, and standard deviation
$\lambda_{0} = 1/\sqrt{0.1} \approx 3.2$ between channels and $10$ in the diagonal blocks,
the Gaussian prior that corresponds to the ridge penalties of the point estimate. Each row
has $162$ free couplings, $6480$ in all. The factorised and full-covariance posteriors were
started from the prior, fitted to the same data, and converged for every channel. The
three-network model was also inverted with $200$ and $500$ seizures, and further cases ($N = 20$, and
$100$ seizures for the three networks) are reported in Appendix~\ref{app:bayes}.

Figure~\ref{fig:bayes_network} compares the prior and the posterior of the seizure couplings
$W^{\sigma_s\sigma_s}$ with the ground truth. Under the prior every one of the $1560$
directed pairs is equally possible. In the feed-forward network the full posterior marks
$113$ couplings as credibly non-zero ($|\mu|/\lambda > 1.96$); these include $69$ of the $78$
true edges. The structure near the SOZ is recovered most clearly, whereas couplings onto
channels recruited late in the seizure remain close to the prior. In the three-network model
the posterior recovers $65$ of the $80$ edges with $15$ false positives. All credible
couplings lie within the three networks: the six weak cross-links, informed only by the few
seizures that cross, are not distinguishable from zero after $50$ seizures. With $200$
seizures the posterior marks $111$ couplings as credible, including $78$ of the $80$ edges,
and four of the six cross-links now stand out from zero ($|\mu|/\lambda$ between $2.1$ and
$4.2$), together with three false couplings between networks. The detected cross-links are
still shrunk by the prior, to about half of their true value. With $500$ seizures all six
cross-links are credible ($|\mu|/\lambda$ between $2.8$ and $7.4$, posterior means $50$--$100\%$
of the true value) and they are the six largest of the $1060$ couplings between networks;
all $80$ edges are recovered, and only five couplings between networks are falsely marked
as credible, four of them negative. Even at this size each cross-link recruited its target
in only $4$--$10$ seizures, which explains why so many seizures are needed. The posterior
means, standard deviations and their ratio for all coupling blocks are shown in
Figures~\ref{fig:bayes_n40_blocks} and~\ref{fig:bayes_three_blocks}. The posterior standard
deviation follows how often each channel occupies each state, and couplings between the
three networks stay close to the prior standard deviation. The SOZ channels are identified
by the largest $W^{\sigma_s\sigma_b}_{ii}$ in both networks.

The two approximations agree on the posterior means, and therefore on the estimated network
(root-mean-square error along the edges $2.71$ against $2.80$ for the feed-forward network),
but only the full-covariance posterior gives credible intervals that can be taken at face
value. For the feed-forward network, $95\%$ of the true couplings lie within its $95\%$
credible intervals, against $77\%$ for the factorised posterior, and the difference is
largest for the couplings of interest: $82\%$ against $46\%$ along the edges and $79\%$
against $37\%$ in the diagonal blocks. In the three-network model the corresponding figures
are $64\%$ against $38\%$ along the edges and $86\%$ against $53\%$ in the diagonal blocks.
Edge detection is good under both posteriors (ROC AUC $0.978$ and $0.982$ for the
full posterior), and the full posterior also ranks edges well by $|\mu|/\lambda$
(AUC $0.970$ and $0.978$).

\begin{figure}[p]
  \centering
  \includegraphics[width=0.8\textwidth]{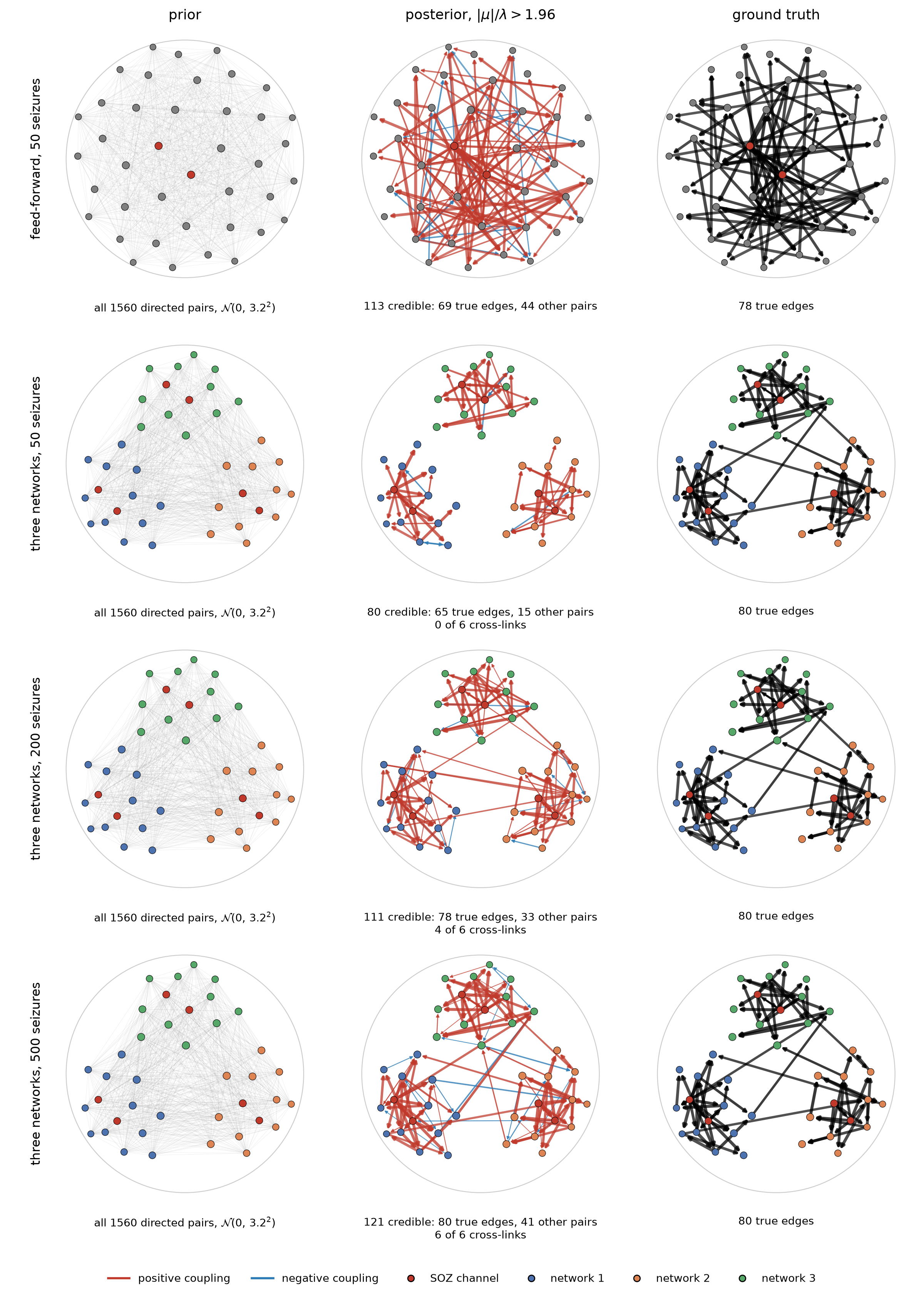}
  \caption{Prior and posterior network of the seizure couplings $W^{\sigma_s\sigma_s}$,
  full-covariance posterior. Top row: feed-forward network, $N = 40$, $50$ seizures; rows two
  to four: three networks, $N = 40$, $50$, $200$ and $500$ seizures. Channels
  are placed on the front of a sphere and shown in projection, in propagation order outwards
  from the SOZ (red), with one patch per network in the three-network model. Left: under
  the prior every directed pair is equally possible, $\mathcal{N}(0, 3.2^{2})$. Middle:
  couplings that the full-covariance posterior marks as credibly non-zero,
  $|\mu|/\lambda > 1.96$; line width is proportional to $|\mu|$, red positive and blue
  negative. Right: the true edges, with line width proportional to the true coupling.}
  \label{fig:bayes_network}
\end{figure}

\section{Application to sEEG recordings}
\label{sec:empirical}

The model was fitted to hand-marked seizures from three patients implanted with
stereo-EEG electrodes (patients A, B and C).

\subsection*{Recordings}

For each patient a set of clips was marked, each containing one seizure: $10$ for patient A,
$19$ for patient B and $7$ for patient C. Every bipolar channel was assigned one of the three states
$\sigma_b$, $\sigma_s$, $\sigma_p$ at a resolution of $\Delta t = 1$\,s, with time measured
from the annotated seizure onset. The clips were treated as independent recordings of
the same chain, so transitions are not counted across clip boundaries. Channels that
never left baseline in any clip were removed before the fit, as described in Section~\ref{sec:estimation}.

\subsection*{Anatomical labels}

Contacts were localised from the post-implantation imaging. Each patient's pial
surfaces were aligned to \texttt{fsaverage} by rigid ICP, and each bipolar channel,
taken at the midpoint of its two contacts, was assigned the Desikan--Killiany region of
the nearest \texttt{fsaverage} vertex and the corresponding lobe. These labels were then
corrected by hand where the automatic labelling was wrong or the channel lay outside the
cortical parcellation, for instance in the amygdala, hippocampus or operculum.
Patient B is implanted
in both hemispheres, so lobes and regions are given separately for each side.

\subsection*{Feed-forward constraint}

With $N \approx 100$ channels and fewer than $20$ seizures, the full model has many more
parameters than the data constrain (Table~\ref{tab:sim_results}). We therefore restricted
the couplings to a single direction of propagation. Let $\tau_{j}^{(c)}$ be the time of
the first $\sigma_s$ mark of channel $j$ in clip $c$, set to one second after the end of
the clip if channel $j$ does not seize in that clip, and let
$\tau_{j} = \operatorname{median}_{c}\, \tau_{j}^{(c)}$. The channels are ranked by
$\tau_{j}$, with ties broken by the mean onset time, and a channel may only be driven by
channels earlier in the ranking,
\begin{equation}
  W_{ij} = 0 \qquad \text{whenever } \operatorname{rank}(j) > \operatorname{rank}(i),
  \quad i \neq j.
  \label{eq:feedforward}
\end{equation}
With the channels in this order $W$ is block lower triangular, so a seizure can never
propagate backwards. The diagonal blocks $W_{ii}$ are unconstrained. Since the objective
separates over target channels~\eqref{eq:decomposition}, the constraint simply removes
the later channels from the sources of each sub-problem. The fit otherwise follows the
simulations: $T = 1$, L-BFGS for each target channel, and Gaussian priors with precision
$0.1$ on the off-diagonal blocks and $0.01$ on the diagonal blocks.

\subsection*{Coupling between shafts, lobes and regions}

To summarise the fitted network, the block norms $S_{ij} = \|W_{ij}\|_{F}$, $i \neq j$,
were summed over groups of channels,
\begin{equation}
  B_{PQ} = \sum_{i \in P} \sum_{j \in Q} S_{ij},
  \label{eq:group_coupling}
\end{equation}
where $P$ and $Q$ are electrode shafts, lobes or regions. The groups are ordered by the
median rank of their channels. The fraction of the between-group drive
$\sum_{P \neq Q} B_{PQ}$ that lies below the diagonal measures how far propagation runs
from earlier to later groups. At the channel level this fraction is one by
construction~\eqref{eq:feedforward}. At the group level it is lower, because the channels
of a group are spread over the propagation order. $B_{PQ}$ is a sum, so groups with
many channels carry more weight.

\begin{table}[htbp]
  \centering
  \caption{sEEG data and feed-forward fits. Channels: bipolar channels considered (total), never
  leaving baseline (silent), and included in the fit. $M$: number of
  transitions. Loss: converged cross-entropy per transition, summed over channels, with
  the entropy floor in brackets, the loss of a model that reproduces the empirical
  transition probabilities exactly. Forward: percentage of the between-group
  drive $B_{PQ}$, $P \ne Q$, from earlier to later groups.}
  \label{tab:empirical}
  \footnotesize
  \setlength{\tabcolsep}{4pt}
  \begin{tabular}{lrrrrrrrrrr}
    \toprule
     & & \multicolumn{3}{c}{channels} & & & & \multicolumn{3}{c}{forward (\%)} \\
    \cmidrule(lr){3-5} \cmidrule(lr){9-11}
    patient & seizures & total & silent & fitted & shafts & $M$ & loss (floor)
      & shaft & lobe & region \\
    \midrule
    A & 10 & 131 & 28 & 103 & 12 & 1262 & 2.01 (0.57) & 77 & 77 & 76 \\
    B & 19 & 129 & 54 & 75  & 13 & 2927 & 1.09 (0.47) & 80 & 71 & 69 \\
    C & 7  & 111 & 20 & 91  & 12 & 806  & 3.19 (1.00) & 79 & 50 & 68 \\
    \bottomrule
  \end{tabular}
\end{table}

\subsection*{Results}

Table~\ref{tab:empirical} summarises the three fits. The fitted network of patient A
is shown in Figures~\ref{fig:A_levels} and~\ref{fig:A_graph}, and those of patients B and
C in Appendix~\ref{app:patients}. In all three
patients about $80\%$ of the drive between electrode shafts runs forward, and a small
number of early shafts accounts for most of the outgoing coupling. The converged loss
stays well above the entropy floor. Part of the gap is due to the feed-forward
constraint: in patient C, the one patient whose channel set is unchanged from the unconstrained
fit, the loss rises from $2.05$ to $3.19$.

\paragraph{Patient A.}
The earliest channels lie on shafts A and M, in the left amygdala
($\tau \approx 16$\,s) and the insula ($\approx 26$\,s), and these two shafts have the
largest summed out-strength. The insula is the strongest source region.
From the amygdala and insula, activity spreads to the superior temporal gyrus and
hippocampus, then to the inferior, middle and basal temporal cortex
($\approx 65$--$75$\,s), and finally to the occipital (cuneus, pericalcarine, lateral
occipital) and parietal regions (precuneus, superior parietal, supramarginal,
$\approx 85$--$115$\,s). At the lobe level the strongest coupling lies within the
temporal lobe. The occipital and parietal lobes are recruited late and drive few later
channels.

\paragraph{Patient B.}
Seizures start in the right paracentral and precentral cortex (shafts A and C,
$\tau \approx 3$\,s). This patient has the most seizures, but most of them remain
focal: in a typical seizure only about a fifth of the fitted channels are recruited. The
strongest couplings run from the right paracentral and precentral cortex to the right
postcentral and supramarginal gyri, with weaker links to the left paracentral and
precentral cortex and to both insulae. Since most of these regions seize in only a
minority of clips, their median onset is set by the censored value
($\approx 110$--$130$\,s). The time axis of the region graph therefore separates the
onset zone from the rest of the network but does not resolve the order of the later
regions.

\paragraph{Patient C.}
Seizures start in the left inferior frontal gyrus (pars opercularis, shaft C,
$\tau < 1$\,s) and spread within a few seconds to the supramarginal, paracentral, superior
frontal, precentral and postcentral cortex and the banks of the superior temporal sulcus.
The precentral gyrus, with $31$ channels, has the largest summed out-strength. Since
the frontal and parietal lobes both contain channels from the earliest few seconds, only
half of the drive between lobes runs forward. Strong frontal-to-parietal and
parietal-to-frontal coupling is present at the same time, and the lobe ordering is not
informative here. A few regions with single channels (insula, superior and inferior
parietal, superior temporal) and the caudal middle frontal gyrus are rarely recruited
and receive little drive.

\begin{figure}[p]
  \centering
  \includegraphics[width=\textwidth]{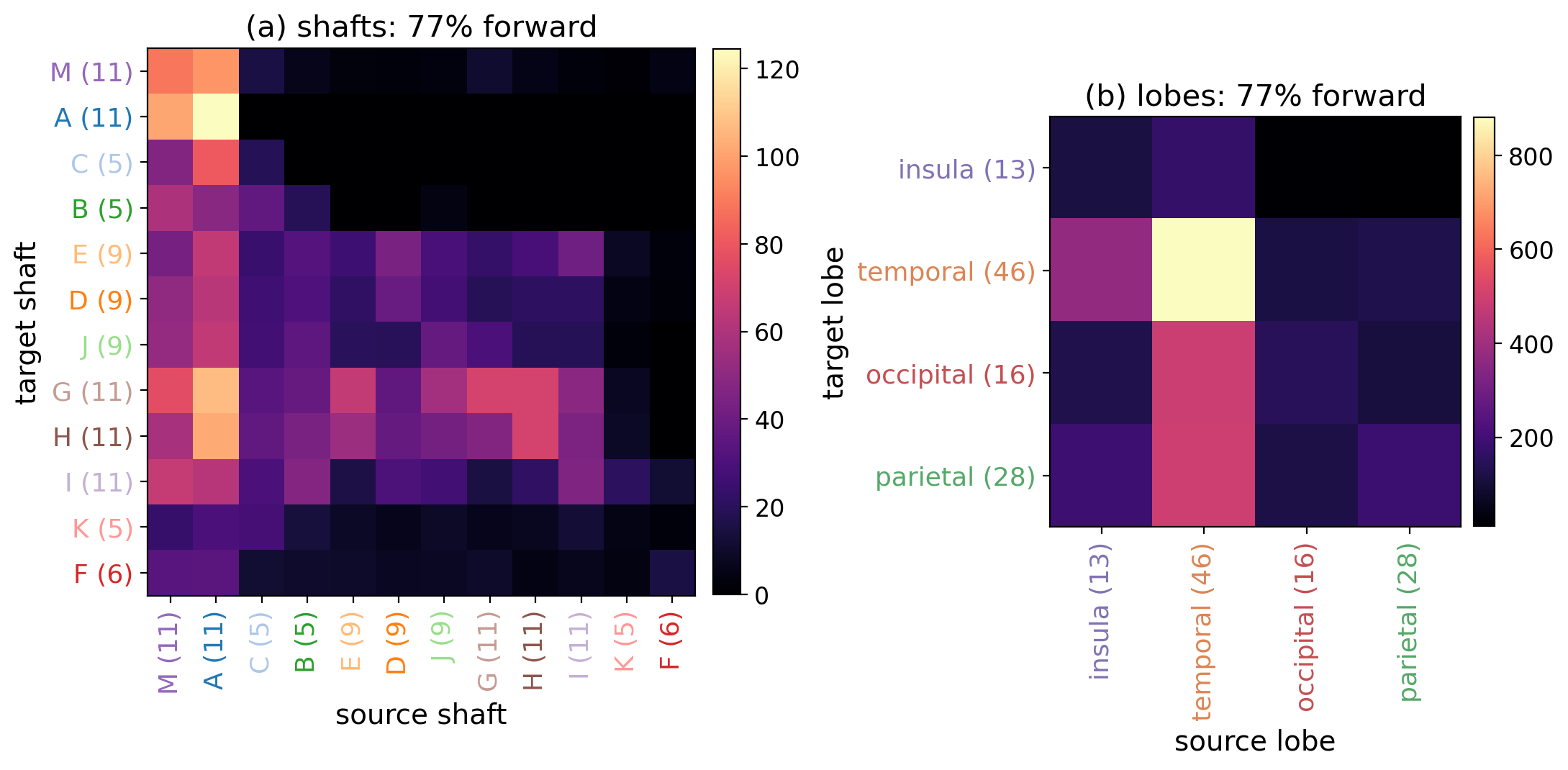}
  \caption{Patient A, feed-forward fit ($103$ channels, $10$ seizures). Summed coupling
  $B_{PQ}$~\eqref{eq:group_coupling} between (a) electrode shafts and (b) lobes, from
  source $Q$ (columns) to target $P$ (rows). Groups are in propagation order and labelled
  with their number of channels. The percentage above each map is the share of the
  between-group drive that runs from earlier to later groups (below the diagonal).}
  \label{fig:A_levels}
\end{figure}

\begin{figure}[p]
  \centering
  \includegraphics[width=\textwidth]{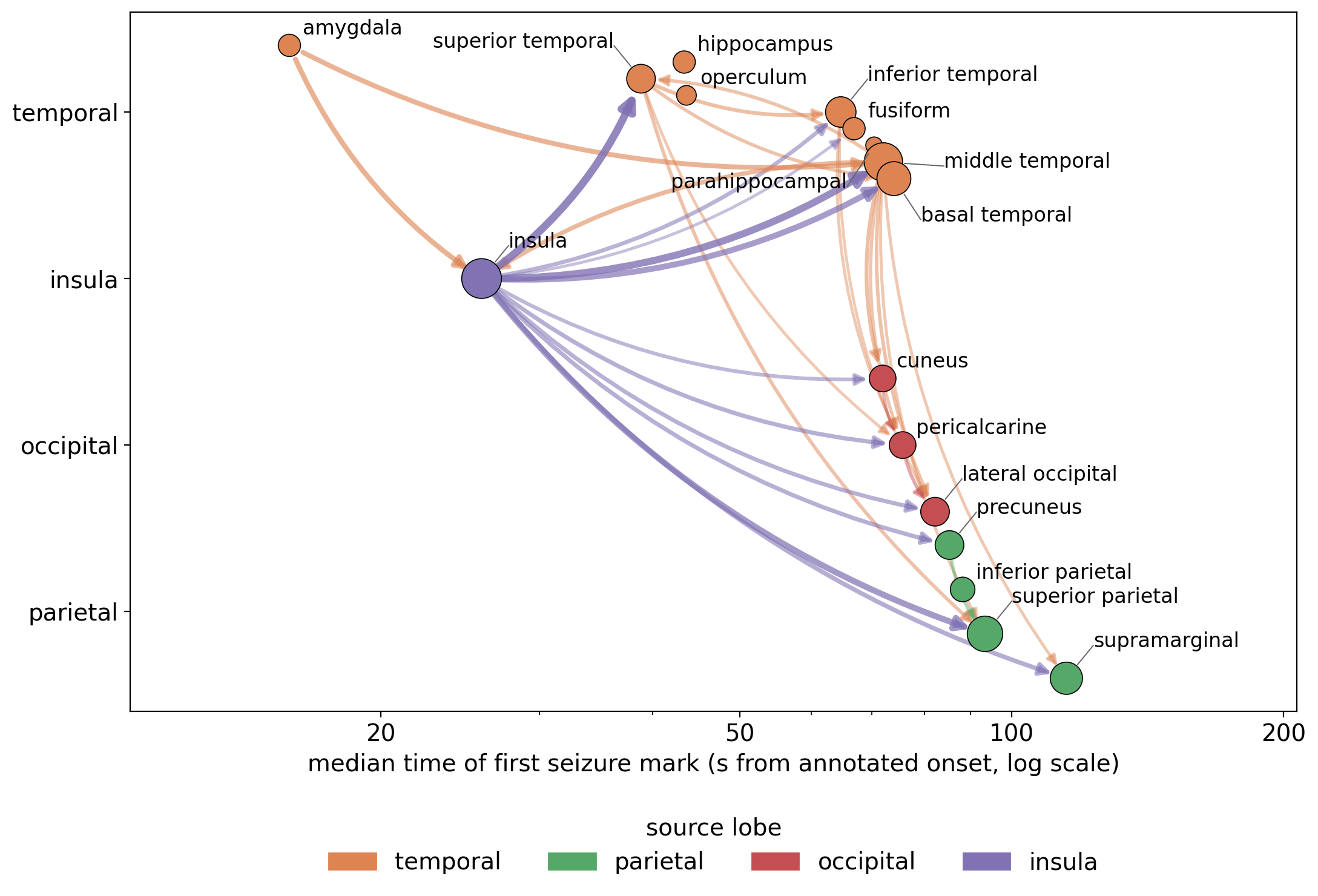}
  \caption{Patient A, the $30$ strongest couplings between regions. Each region is placed
  at the median onset time of its channels (log scale) and in the row of its lobe. Arrow
  colour gives the source lobe, arrow width the summed coupling and node size the number
  of channels.}
  \label{fig:A_graph}
\end{figure}

\section{Discussion}

This paper describes a network model of epileptic seizures recorded with stereo-EEG,
based on a Markov chain. Each sEEG channel is visually marked as being in one of three
states (baseline, seizure or postictal activity) in every second. The observed
transitions between these states are inverted to estimate the transition probabilities
of the Markov model, and the fitted couplings are used to infer the underlying seizure
network, that is, the interactions between different regions during the seizure.

The model is a kinetic Potts model~\citep{wu1982} with Glauber-type (heat-bath)
transition probabilities~\citep{glauber1963} and asymmetric couplings, the multi-state
analogue of the kinetic Ising models used for network reconstruction~\citep{roudi2011,nguyen2017}.
Because the couplings are asymmetric, the model does not relax to an equilibrium
Boltzmann distribution; it describes the non-equilibrium spread of a seizure. It
assumes a separation of time scales. Within a channel, activity relaxes to an
equilibrium over the three states set by its current input much faster than the window
$\Delta t = 1$\,s, whereas recruitment between channels takes place over one or more
windows. This is in line with microelectrode recordings, in which the seizure invades
neighbouring cortex as a slowly advancing ictal wavefront, held back by surrounding
inhibition~\citep{schevon2012,smith2016}. Each transition can therefore be read as a
local heat-bath equilibrium of the channel over one window, given the network
configuration in the previous window~\eqref{eq:softmax}. The diagonal blocks $W_{ii}$
describe how strongly a channel's current state persists, and the off-diagonal blocks
$W_{ij}$ describe how a change spreads between channels. Propagation faster than
$\Delta t$ cannot be resolved as directed coupling and is absorbed into the channels'
own excitability.

A simple biological picture that approximates this Markov chain separates fast
intrinsic dynamics from slow inputs. The activity of each channel is described by a
fast variable that, for a fixed input, relaxes well within $\Delta t$ to a unique
equilibrium distribution over three regions of its state space, corresponding to
baseline, seizure and postictal activity. All memory then resides in slow inputs: the
extrinsic drive from other channels and a self-input from slow local processes in the
channel itself, such as the accumulation of extracellular potassium~\citep{frohlich2008}
or the breakdown of chloride homeostasis and GABAergic inhibition~\citep{huberfeld2007,lillis2012}.
Similar ideas underlie the Epileptor, in which a slow permittivity variable moves the
fast subsystem between interictal and ictal regimes~\citep{jirsa2014} and couples
regions during recruitment~\citep{proix2014}. If these inputs are set by the network
configuration in the previous window, change little within a window, and each input
lowers the free energy of a region linearly, then the equilibrium probability of
finding channel $i$ in state $s$ is proportional to $\exp(h_i^{s}/T)$, which is the
transition probability~\eqref{eq:softmax}. In this picture the self-coupling $W_{ii}$
enters in the same way as the coupling $W_{ij}$ from other channels, and $T$ describes
the variability of the fast dynamics. The reduction requires the slow inputs to carry a
memory of about one window. If a slow process instead integrates over many windows, as
the permittivity variable of the Epileptor does over the course of a seizure, a
first-order Markov model is no longer adequate and the memory has to be modelled
explicitly. A simple extension is to enlarge the state space so that each transition
depends on the activity over several past windows, or to add a hidden slow variable to
each channel. 

Stereo-EEG has a further, well-known clinical limitation: it samples only a small
number of points in an extended epileptic network. The unfolded human neocortex has a
surface area of about $0.2$\,m$^{2}$ ($973$\,cm$^{2}$ per hemisphere)~\citep{vanessen2012}
and a mean thickness of about $2.5$\,mm~\citep{fischl2000}, giving a cortical volume of
roughly $5 \times 10^{5}$\,mm$^{3}$. A typical implantation of about $200$ contacts
($100$ bipolar channels), each sampling on the order of $1$\,mm$^{3}$, therefore records
directly from about $200$\,mm$^{3}$, or roughly $0.04\%$ of the cortex. Even with more
generous assumptions about the volume seen by each contact, sEEG covers less than $5\%$
of the brain~\citep{shu2022}, and inadequate coverage can lead to misidentification of
the seizure onset zone~\citep{jaber2024}. The model therefore gives only a partial view
of the network, and the estimated couplings are between sampled channels only; an
estimated coupling may be relayed through regions that were not recorded. Moreover, a
Markov process that is observed on a subset of its nodes is in general no longer
Markov, since the hidden nodes carry memory~\citep{dunn2013}. Given the sparse sampling
of sEEG, some such memory effects are very likely. In clinical practice the network is
assessed from the ranking of channels by their time of seizure onset, as in the
epileptogenicity index~\citep{bartolomei2008}. The Markov model adds one further level
of information by estimating the couplings between channels, and therefore the strength
and direction of their interactions.

Any estimate of the couplings between brain regions from recorded seizures is limited in
three ways: by the sparse sampling of the brain, by the small number of seizures that
can be recorded, and by the assumptions of the model. The first two are set by the
clinical purpose of the investigation. The number of electrodes is limited by safety,
since every trajectory carries a small risk of haemorrhage or
infection~\citep{cardinale2013,mullin2016}, and the monitoring is kept as short as the
clinical question allows, so that only a limited number of seizures is recorded. Only the
model can be changed. The first-order Markov model is deliberately simple: it has one
coupling block per pair of channels and, apart from a weak Gaussian prior that shrinks
the couplings towards zero, it makes no assumption about which channels are connected.
Even so, the simulations show that tens of seizures are needed to recover the network,
and more than a hundred for its weakest links. A more detailed model would have more
parameters and would need still more seizures. Models of seizure spread have avoided this
by constraining the connectivity with priors, for example structural connectivity from
diffusion imaging~\citep{jirsa2017,proix2017,hashemi2020}, but their estimates then
depend on these priors. Structural connectivity also captures only one route of
propagation. Seizures spread in part along axonal pathways, but also more slowly through
the cortex, as an ictal wavefront that advances once the surrounding inhibition
fails~\citep{trevelyan2006,schevon2012}, and through mechanisms that do not depend on
synaptic transmission alone, such as the diffusion of extracellular potassium and
electric field effects~\citep{jefferys1995,zhang2014,martinet2017} and the recruitment of
astrocytes and glial networks~\citep{gomezgonzalo2010,diazverdugo2019}. A neural field
model that combines wave propagation through the cortex with coupling through white
matter tracts accounts for much of the diversity of seizure propagation seen in
patients~\citep{proix2018}. The couplings of the Markov model are not tied to any one of
these mechanisms: they describe the net effect of one channel on another, however it is
transmitted. Given the limitations of sEEG, a first-order Markov model is therefore
likely to give a reasonable estimate of the network, whereas more complex extensions
will not necessarily improve it.

The simulations show how many seizures are needed to recover the network. In the
single feed-forward networks the seizure onset zone was identified in almost all data
sets from $10$ seizures onwards, and from few seizures the model identified it more
often than counting first onsets (Table~\ref{tab:sim_results}). The diagonal blocks
were recovered considerably better than the off-diagonal blocks. The relative error of
$W$ fell below $0.5$ with $20$ seizures for $N = 10$ channels, but required $80$
seizures for $N = 20$, and for $N = 40$ it remained above $0.6$, mainly because the
off-diagonal couplings are shrunk by the prior even when their pattern is recovered.
In the network of three sub-networks with $40$ channels, all onset zones were
identified only from about $40$ seizures, and the error reached about $0.5$ with $80$
seizures. In clinical practice, an sEEG investigation records only a limited number of
seizures, and $80$ seizures are rarely feasible unless the patient has very frequent
seizures. The weak links between the three sub-networks were the hardest part of the
network to recover: their AUC stayed below chance up to $40$ seizures and reached
$0.89$ only with $200$ seizures (Figure~\ref{fig:N40_3_maps_long}). The Bayesian inversion
gives the same picture: with $200$ seizures the full-covariance posterior marked four of the
six links as credible, and all six only with $500$ seizures, when each link had recruited
its target only $4$--$10$ times (Figure~\ref{fig:bayes_network}). The simulations
therefore show how difficult it is to define the epileptic network when it is complex,
for example when several networks are linked by weak couplings. Such networks are
expected in multifocal epilepsies, such as tuberous sclerosis complex with multiple
epileptogenic tubers~\citep{alexander2022}, GATOR1-related focal epilepsies with
seizures arising from different regions~\citep{baldassari2019}, or grey matter
heterotopia, where the epileptogenic network involves both the heterotopic nodules and
the overlying cortex~\citep{pizzo2017}.

The method was applied to sEEG recordings from three patients, with the aim of
modelling the network of seizure propagation. The fitted networks showed (1) spread
from the amygdala and insula to the temporal lobe and then to occipital and parietal
cortex, (2) spread from the right paracentral and precentral cortex to the postcentral
and supramarginal gyri, with weaker links to the contralateral central cortex and both
insulae, and (3) spread from the left inferior frontal gyrus to frontal, central and
parietal cortex. The model cannot be validated against a ground truth in patients, but
these networks are consistent with the propagation pathways described in stereo-EEG
studies: early involvement of the amygdala and insula, with spread through the temporal
neocortex and on to the perisylvian and temporo-parieto-occipital regions in temporal
and temporal `plus' epilepsies~\citep{bartolomei2001,isnard2004,barba2007}, and
involvement of premotor, precentral and opercular cortex with spread along frontoparietal
and opercular connections in frontal and central seizures~\citep{bonini2014,enatsu2016}.
The approach is therefore a promising candidate for further testing and
validation in larger patient cohorts.

\section{Conclusion}
\label{sec:conclusion}

We have presented a directed Potts--Markov model of seizure progression in which the
couplings between sEEG channels give the strength and direction of seizure spread. It
adds the interactions between regions to the clinical picture, which is otherwise based
on the order in which channels are recruited. Recovering the full network, and in
particular weak links between separate networks such as those expected in multifocal
epilepsies, requires more seizures than an sEEG investigation usually records; in
simulation all weak links between networks were found only with $500$ seizures. Together
with the sparse sampling of sEEG, this limits how much of the epileptic network can be
recovered from seizures alone, whatever the model. The model is therefore deliberately
simple: it is not constrained by structural priors, and its couplings describe the net
effect of one channel on another, whatever the mechanism of spread. The next step is
validation in larger cohorts, ideally against the outcome of surgery and
neuromodulation.

\clearpage
\section*{Acknowledgements}

Claude Opus 5.5 (Anthropic) was used as an assistant in writing the analysis code and in
refining the language of the manuscript. All code, derivations, results and text were
reviewed and verified by the author, who takes full responsibility for the content of
this work.

\bibliographystyle{unsrtnat}
\bibliography{Internodal_Connectivity}

\clearpage
\appendix
\counterwithin{figure}{section}
\counterwithin{table}{section}

\section{Bayesian inversion}
\label{app:bayes}

This appendix gives the derivation of the Bayesian inversion of Section~\ref{sec:bayes} and
further results on simulated data.

\subsection{Effect of the prior}
\label{app:bayes_prior}

\begin{figure}[htbp]
  \centering
  \includegraphics[width=0.9\textwidth]{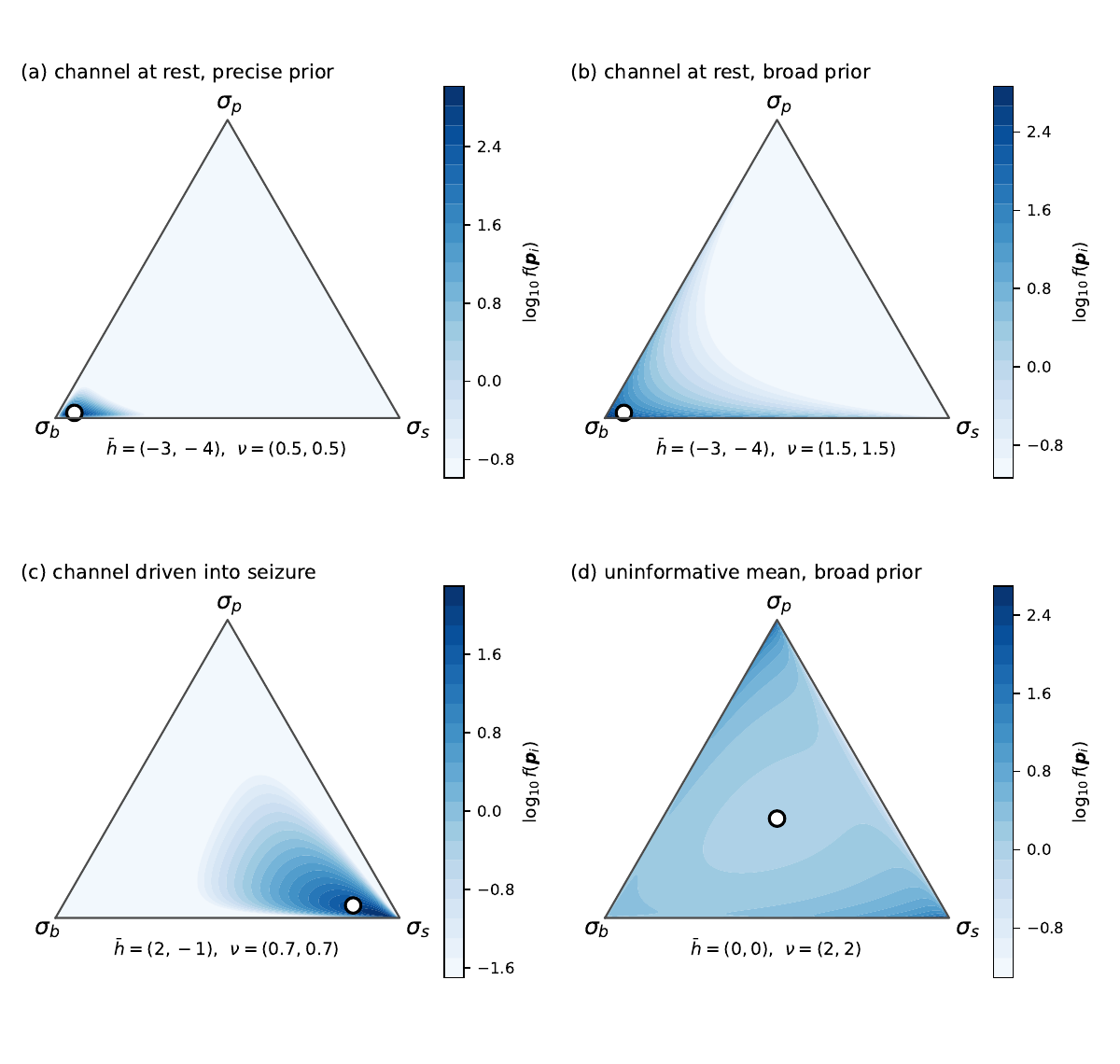}
  \caption{Logistic-normal density~\eqref{eq:bayes_logistic_normal} of the transition
  probabilities $\bm{p}_{i}$ on the simplex $\Delta^{2}$, with vertices at baseline
  ($\sigma_b$), seizure ($\sigma_s$) and postictal ($\sigma_p$) activity, and $T = 1$.
  Shading is $\log_{10} f$, over four decades below its maximum; the open circle marks the
  softmax of the mean field, $\Gamma(\bar{h}_{i})$. (a) A channel at rest with a precise
  prior: the density is concentrated near the baseline vertex. (b) The same mean with a
  broader prior: the density spreads along the baseline--seizure and baseline--postictal
  edges. (c) A channel driven towards seizure. (d) Zero mean field with a broad prior: the
  density moves towards the vertices of the simplex rather than its centre.}
  \label{fig:logistic_normal}
\end{figure}

Each free coupling is an independent Gaussian random variable,
\begin{equation}
  W^{sr}_{ij} \sim \mathcal{N}\!\left( \mu^{sr}_{ij}, \left(\lambda^{sr}_{ij}\right)^{2} \right),
  \label{eq:bayes_prior}
\end{equation}
with $\mu^{sr}_{ij} = \lambda^{sr}_{ij} = 0$ for the entries fixed by the gauge
\eqref{eq:gauge}. Given $\bm{s}^{n-1}$, the field (with $\theta$ absorbed into the diagonal
blocks) is a sum of independent Gaussians with the mean $\bar{h}_{i}^{s}$ and variance
$(\nu_{i}^{s})^{2}$ of~\eqref{eq:bayes_field_moments}. Under the gauge the baseline field
vanishes, $h_{i}^{\sigma_b} = 0$, and the two remaining fields are sums over disjoint sets of
couplings and therefore independent,
\begin{equation}
  \bm{x}_{i}
    = \frac{1}{T} \begin{pmatrix} h_{i}^{\sigma_s} \\ h_{i}^{\sigma_p} \end{pmatrix}
    \sim \mathcal{N}\!\left( \bm{m}_{i}, \bm{\Sigma}_{i} \right),
  \qquad
  \bm{m}_{i} = \frac{1}{T} \begin{pmatrix} \bar{h}_{i}^{\sigma_s} \\ \bar{h}_{i}^{\sigma_p} \end{pmatrix},
  \qquad
  \bm{\Sigma}_{i} = \frac{1}{T^{2}}
      \begin{pmatrix} \left(\nu_{i}^{\sigma_s}\right)^{2} & 0 \\
                      0 & \left(\nu_{i}^{\sigma_p}\right)^{2} \end{pmatrix}.
  \label{eq:bayes_x_gauss}
\end{equation}
With the baseline as reference, the softmax~\eqref{eq:gamma} is the additive logistic
transformation, and its inverse the additive log-ratio,
\begin{equation}
  \bm{p}_{i}
    = \frac{1}{1 + e^{x_{i,1}} + e^{x_{i,2}}}
      \begin{pmatrix} 1 \\ e^{x_{i,1}} \\ e^{x_{i,2}} \end{pmatrix},
  \qquad
  \operatorname{alr}\!\left( \bm{p}_{i} \right)
    = \begin{pmatrix}
        \log \left( p_{i}^{\sigma_s} / p_{i}^{\sigma_b} \right) \\
        \log \left( p_{i}^{\sigma_p} / p_{i}^{\sigma_b} \right)
      \end{pmatrix}
    = \bm{x}_{i}.
  \label{eq:bayes_alr}
\end{equation}
The map $\bm{x}_{i} \mapsto \bm{p}_{i}$ is a bijection from $\mathbb{R}^{2}$ onto the interior
of $\Delta^{2}$, so $\bm{p}_{i}$ is logistic-normal~\citep{aitchison1980}. Its density with
respect to $(p_{i}^{\sigma_s}, p_{i}^{\sigma_p})$ is the Gaussian density of $\bm{x}_{i}$ times
the Jacobian $\left( p_{i}^{\sigma_b} p_{i}^{\sigma_s} p_{i}^{\sigma_p} \right)^{-1}$,
\begin{equation}
  f\!\left( \bm{p}_{i} \,\middle|\, \bm{s}^{n-1} \right)
    = \frac{1}{2\pi \left| \bm{\Sigma}_{i} \right|^{1/2}}
      \frac{1}{p_{i}^{\sigma_b}\, p_{i}^{\sigma_s}\, p_{i}^{\sigma_p}}
      \exp\!\left( -\frac{1}{2}
        \left( \operatorname{alr}(\bm{p}_{i}) - \bm{m}_{i} \right)^{\!\top}
        \bm{\Sigma}_{i}^{-1}
        \left( \operatorname{alr}(\bm{p}_{i}) - \bm{m}_{i} \right) \right),
  \label{eq:bayes_logistic_normal}
\end{equation}
which, with $\bm{\Sigma}_{i}$ diagonal, factorises over the two log-odds. As
$\nu_{i}^{s} \to 0$ the density concentrates on $\Gamma(\bar{h}_{i})$, and as the prior
variances grow it spreads towards the vertices of the simplex
(Figure~\ref{fig:logistic_normal}). The fields of different target channels are built from
disjoint rows $W_{i\cdot}$, so the density of the whole network is the product of the channel
densities.

\subsection{Factorised posterior}
\label{app:bayes_mf}

The prior is $p_{0}(W^{sr}_{ij}) = \mathcal{N}(\mu^{sr}_{0,ij}, (\lambda^{sr}_{0,ij})^{2})$, and
the factorised posterior has the form~\eqref{eq:bayes_prior}, with means $\mu$ and standard
deviations $\lambda$ that minimise the free energy~\eqref{eq:bayes_free_energy}, whose
divergence term is a sum over the free couplings of
\begin{equation}
  \operatorname{KL}\!\left[ q \,\middle\|\, p_{0} \right]
    = \log \frac{\lambda^{sr}_{0,ij}}{\lambda^{sr}_{ij}}
      + \frac{\left( \lambda^{sr}_{ij} \right)^{2}
              + \left( \mu^{sr}_{ij} - \mu^{sr}_{0,ij} \right)^{2}}
             {2 \left( \lambda^{sr}_{0,ij} \right)^{2}}
      - \frac{1}{2}.
  \label{eq:bayes_kl}
\end{equation}
Writing $W^{sr}_{ij} = \mu^{sr}_{ij} + \lambda^{sr}_{ij}\, \epsilon^{sr}_{ij}$ with
$\epsilon^{sr}_{ij} \sim \mathcal{N}(0, 1)$, the derivatives pass inside the expectation, and
\begin{equation}
  \frac{\partial \mathcal{F}}{\partial \mu^{sr}_{ij}}
    = - \frac{1}{T} \sum_{\bm{s} \in \Omega'} n_{\bm{s}}\,
        \bar{\phi}_{i}^{s}(\bm{s})\, \delta_{s_{j}, r}
      + \frac{\mu^{sr}_{ij} - \mu^{sr}_{0,ij}}{\left( \lambda^{sr}_{0,ij} \right)^{2}},
  \qquad
  \bar{\phi}_{i}^{s}(\bm{s})
    = y_{i}^{s}(\bm{s}) - \mathbb{E}_{q}\!\left[ p_{i}^{s}(\bm{s}) \right],
  \label{eq:bayes_grad_mu}
\end{equation}
where the expected residual compares the data with the mean of the logistic-normal
distribution rather than with the softmax of the mean field. For the standard deviation,
Stein's lemma turns the derivative into the expected curvature of the cross-entropy, and
setting it to zero gives the update
\begin{equation}
  \frac{1}{\left( \lambda^{sr}_{ij} \right)^{2}}
    = \frac{1}{\left( \lambda^{sr}_{0,ij} \right)^{2}}
      + \frac{1}{T^{2}} \sum_{\bm{s} \in \Omega'} n_{\bm{s}}\,
        \mathbb{E}_{q}\!\left[ p_{i}^{s}(\bm{s}) \left( 1 - p_{i}^{s}(\bm{s}) \right) \right]
        \delta_{s_{j}, r}.
  \label{eq:bayes_precision_mf}
\end{equation}
Each transition in which channel $j$ occupied state $r$ adds
$\mathbb{E}_{q}[p_{i}^{s}(1 - p_{i}^{s})]/T^{2}$ to the precision, which is largest when the next
state of channel $i$ is uncertain and vanishes when it is predictable. A coupling whose
source state never occurs keeps its prior variance, the Bayesian counterpart of the
unconstrained couplings of silent channels. Because $0 \le p(1-p) \le 1/4$,
\begin{equation}
  \lambda^{sr}_{\min,ij} \le \lambda^{sr}_{ij} \le \lambda^{sr}_{0,ij},
  \qquad
  \frac{1}{\left( \lambda^{sr}_{\min,ij} \right)^{2}}
    = \frac{1}{\left( \lambda^{sr}_{0,ij} \right)^{2}}
      + \frac{1}{4T^{2}} \sum_{\bm{s} \in \Omega'} n_{\bm{s}}\, \delta_{s_{j}, r},
  \label{eq:bayes_lambda_bounds}
\end{equation}
so the data can only reduce the variance below its prior value and the variances cannot
diverge, whatever the means. Any instability of the inversion therefore lies in the means:
for a transition that is always or never observed, the data term pushes $\mu$ outwards and
only the prior keeps it finite. As $\lambda \to 0$ the logistic-normal distribution collapses
onto $\Gamma(\bar{h}_{i})$ and~\eqref{eq:bayes_grad_mu} is the gradient of the point estimate
with a ridge penalty; with, in addition, $\lambda_{0} \to \infty$ it is the maximum-likelihood
gradient.

The expectations are two-dimensional integrals over $\bm{x}_{i}$, computed by a
tensor-product Gauss--Hermite rule with nodes $\xi_{k}$ and weights $w_{k}$,
\begin{equation}
  \mathbb{E}_{q}\!\left[ g\!\left( \bm{p}_{i} \right) \right]
    \approx \frac{1}{\pi} \sum_{k=1}^{K} \sum_{l=1}^{K} w_{k} w_{l}\,
      g\!\left( \Gamma\!\left( 0,\;
        \bar{h}_{i}^{\sigma_s} + \sqrt{2}\, \nu_{i}^{\sigma_s} \xi_{k},\;
        \bar{h}_{i}^{\sigma_p} + \sqrt{2}\, \nu_{i}^{\sigma_p} \xi_{l} \right) \right),
  \label{eq:bayes_gauss_hermite}
\end{equation}
with $g(\bm{p}) = p^{s}$ for the mean and $g(\bm{p}) = p^{s}(1 - p^{s})$ for the variance. Each
iteration computes the field moments~\eqref{eq:bayes_field_moments} for every observed
configuration, evaluates the expectations, updates the means by a gradient step projected
onto the gauge and the standard deviations by~\eqref{eq:bayes_precision_mf}, and repeats
until $\mathcal{F}$ converges. The problem separates into $N$ independent problems, one per
target channel, each with $4(N-1) + 6$ means and as many variances.

\subsection{Full-covariance posterior}
\label{app:bayes_fc}

The data constrain couplings jointly: two channels that are often in seizure together drive
channel $i$ in the same transitions. The factorisation is therefore dropped, and the free
couplings of row $i$, $\bm{w}_{i} \in \mathbb{R}^{D}$, $D = 4(N-1) + 6$, have the posterior
$q(\bm{w}_{i}) = \mathcal{N}(\bm{\mu}_{i}, \bm{C}_{i})$. The fields are a linear map of
$\bm{w}_{i}$,
\begin{equation}
  \begin{pmatrix} h_{i}^{\sigma_s}(\bm{s}) \\ h_{i}^{\sigma_p}(\bm{s}) \end{pmatrix}
    = \bm{A}_{i}(\bm{s})\, \bm{w}_{i},
  \qquad
  \left[ \bm{A}_{i}(\bm{s}) \right]_{s',\,(s,r,j)} = \delta_{s',\, s}\, \delta_{s_{j},\, r},
  \label{eq:bayes_design}
\end{equation}
so that $\bm{x}_{i} \sim \mathcal{N}(\bm{A}_{i}\bm{\mu}_{i}/T,\; \bm{A}_{i}\bm{C}_{i}\bm{A}_{i}^{\top}/T^{2})$.
The variance of each field now includes the covariances of the co-active couplings, and the
fields towards seizure and postictal activity are correlated, so the logistic-normal
density~\eqref{eq:bayes_logistic_normal} is tilted along the edge between the seizure and
postictal vertices. The divergence in~\eqref{eq:bayes_free_energy} becomes
\begin{equation}
  \operatorname{KL}\!\left[ q \,\middle\|\, p_{0} \right]
    = \frac{1}{2} \left(
        \operatorname{tr}\!\left( \bm{C}_{0,i}^{-1} \bm{C}_{i} \right)
        + \left( \bm{\mu}_{i} - \bm{\mu}_{0,i} \right)^{\!\top} \bm{C}_{0,i}^{-1}
          \left( \bm{\mu}_{i} - \bm{\mu}_{0,i} \right)
        - D
        + \log \frac{\left| \bm{C}_{0,i} \right|}{\left| \bm{C}_{i} \right|} \right).
  \label{eq:bayes_kl_full}
\end{equation}
By Bonnet's and Price's theorems, the gradients of a Gaussian expectation with respect to the
mean and the covariance are the expected gradient and half the expected Hessian of the
integrand~\citep{opper2009}. The Hessian of the cross-entropy with respect to the two free
fields is the covariance of the multinomial outcome,
\begin{equation}
  \bm{H}_{i}(\bm{s})
    = \begin{pmatrix}
        p_{i}^{\sigma_s} \left( 1 - p_{i}^{\sigma_s} \right) & - p_{i}^{\sigma_s} p_{i}^{\sigma_p} \\
        - p_{i}^{\sigma_s} p_{i}^{\sigma_p} & p_{i}^{\sigma_p} \left( 1 - p_{i}^{\sigma_p} \right)
      \end{pmatrix},
  \label{eq:bayes_hessian}
\end{equation}
which gives the gradient with respect to the means,
\begin{equation}
  \nabla_{\bm{\mu}_{i}} \mathcal{F}
    = - \frac{1}{T} \sum_{\bm{s} \in \Omega'} n_{\bm{s}}\,
        \bm{A}_{i}(\bm{s})^{\top} \bar{\bm{\phi}}_{i}(\bm{s})
      + \bm{C}_{0,i}^{-1} \left( \bm{\mu}_{i} - \bm{\mu}_{0,i} \right),
  \label{eq:bayes_grad_mu_full}
\end{equation}
and the covariance update~\eqref{eq:bayes_precision}. Its data term accumulates
$\mathbb{E}_{q}[H_{i}^{ss'}]/T^{2}$ for couplings $(s, r, j)$ and $(s', r', k)$ over every
transition in which channel $j$ is in state $r$ and channel $k$ in state $r'$ at the same
time, so couplings become correlated in the posterior exactly when their sources are
co-active in the data.

The diagonal of~\eqref{eq:bayes_precision} is~\eqref{eq:bayes_precision_mf}: the factorised
posterior keeps the diagonal of the posterior precision and discards the rest. Its variances
are the conditional variances $1/[\bm{C}_{i}^{-1}]_{kk}$, whereas the full posterior gives
the marginal variances $[\bm{C}_{i}]_{kk}$, and $[\bm{C}_{i}]_{kk} \ge 1/[\bm{C}_{i}^{-1}]_{kk}$
for any positive-definite matrix, with equality only when coupling $k$ is uncorrelated with
the others. If channels $j$ and $k$ enter and leave seizure in the same steps, the data give
no information along $W^{s\sigma_s}_{ij} - W^{s\sigma_s}_{ik}$; the full posterior keeps the
prior variance along that direction and a strong negative correlation between the two
couplings. The negative off-diagonal term of~\eqref{eq:bayes_hessian} also makes the drives
of a single source towards seizure and towards postictal activity positively correlated,
since the data constrain their difference more tightly than their common level. The matrix
$\bm{H}_{i}(\bm{s})$ is positive definite, since the softmax probabilities are all positive,
and none of its eigenvalues exceeds $1/2$. The Hessian of $\mathcal{F}$ with respect to $\bm{\mu}_{i}$ is the right-hand side
of~\eqref{eq:bayes_precision}, so at the covariance fixed point the step
$\bm{\mu}_{i} \leftarrow \bm{\mu}_{i} - \bm{C}_{i} \nabla_{\bm{\mu}_{i}} \mathcal{F}$, projected
onto the gauge, is a Newton step with the expected Hessian. The expectations are computed by
the Gauss--Hermite rule~\eqref{eq:bayes_gauss_hermite} on nodes rotated by the Cholesky factor
of the field covariance. The rows still decouple; the cost is one $D \times D$ matrix per row,
$O(N^{3})$ operations per iteration and channel against $O(N)$ for the factorised posterior,
which is modest for the channel counts of sEEG.

\subsection{Results on simulated data}
\label{app:bayes_results}

Both posteriors were fitted to recordings simulated from the networks of
Section~\ref{sec:simulation}, with the prior described there. Each was fitted by alternating
a damped update of the (co)variances with a minimisation over the means by L-BFGS, followed
by a joint L-BFGS over all parameters. The data comprised $2257$ and $5064$ transitions over
$206$ and $498$ input configurations for $20$ and $50$ seizures with $N = 20$, $4518$
transitions over $568$ configurations for the feed-forward network with $N = 40$, and
$28\,019$, $42\,670$ and $100\,863$ transitions over $419$, $774$ and $1464$ configurations for
$50$, $100$ and $200$ seizures of the three-network model, whose rarer onsets lengthen the
interictal periods.

Table~\ref{tab:bayes} summarises the comparison. In every case the two approximations agree
on the posterior means, and the root-mean-square error along the edges differs by less than
$10\%$. The marginal standard deviations of the full posterior are larger than the factorised
ones for every coupling (median ratio $1.60$ for $N = 20$ and $1.48$ for $N = 40$), and only
the full posterior is calibrated: its median standardised error $|\mu - W|/\lambda$ is close
to or below the value $0.674$ of a calibrated posterior, whereas the factorised posterior
would need its standard deviations inflated by a factor of about $1.6$ ($N = 20$, $20$
seizures) to $2.3$ ($50$ seizures). The factorised posterior becomes more overconfident, not
less, as the number of seizures grows, and it underestimates the uncertainty most for the
edges and the diagonal couplings that identify the SOZ. Posterior correlations are sparse:
$0.1$--$0.2\%$ of the pairs of couplings have $|\rho| > 0.5$, the strongest of them between the
diagonal block of a channel and the couplings from its true inputs, and between the drives
of one source towards seizure and towards postictal activity.

In the three-network model most couplings between networks are barely informed by the data
and remain near the prior under both approximations, which makes both posteriors appear
conservative overall. The coverage of the informed couplings shows the difference between
them. The coverage of the edges under the full posterior, $64$--$69\%$, is lower than for
the single feed-forward network, and almost all of the edges it misses ($94$--$99\%$) are
underestimated. A likely reason is saturation: a channel is often recruited by several
seizing inputs at once, and a single strong input already makes recruitment almost certain,
so the data bound such a coupling from below rather than fix it, and the prior pulls the
posterior mean towards zero. This is a limitation of the Gaussian form and of a prior
centred on zero, shared by both approximations. The cross-links are the hardest edges to
recover; their median $|\mu|/\lambda$ under the full posterior is $0.37$, $0.17$ and $0.75$
for $50$, $100$ and $200$ seizures, against $1.6$, $2.0$ and $2.7$ for the edges within
networks. With $500$ seizures all six cross-links are credible under the full posterior,
whereas the factorised posterior, overconfident as before, marks $47$ couplings between
networks as credible, $41$ of them false.

At these sizes the two approximations cost about the same: one evaluation of $\mathcal{F}$
and its gradient takes $22$--$23$\,ms for either, and with the same single damped variance
step the factorised posterior needed a median of $8$ alternations against $9$--$10$ for the
full posterior. The posterior correlations of a row spread over about half of its parameter
space, so the covariance is not well approximated by a low-rank correction to a diagonal
matrix.

\begin{table}[htbp]
  \centering
  \caption{Factorised (MF) and full-covariance (FC) posteriors on identical simulated data.
  Coverage: fraction of true couplings within the $95\%$ credible interval
  $\mu \pm 1.96\lambda$, overall and by class (diagonal blocks, true edges, non-edges);
  median $|z|$: median of $|\mu - W|/\lambda$ ($0.674$ for a calibrated posterior); RMSE:
  root-mean-square error of the posterior mean along the true edges; AUC: area under the ROC
  curve for edge detection, ranking channel pairs by the posterior mean or by
  $|\mu|/\lambda$.}
  \label{tab:bayes}
  \footnotesize
  \setlength{\tabcolsep}{4pt}
  \begin{tabular}{@{}llccccccccc@{}}
    \toprule
    & & \multicolumn{4}{c}{95\% coverage} & & & \multicolumn{2}{c}{AUC} \\
    \cmidrule(lr){3-6} \cmidrule(lr){9-10}
    case & & all & diag. & edge & non-edge & median $|z|$ & RMSE edge & mean & $|\mu|/\lambda$ \\
    \midrule
    feed-forward, $N = 20$, $20$ seizures & MF & 0.73 & 0.53 & 0.41 & 0.78 & 1.08 & 3.07 & 0.953 & 0.931 \\
                                          & FC & 0.95 & 0.90 & 0.81 & 0.98 & 0.60 & 2.98 & 0.963 & 0.963 \\
    \addlinespace
    feed-forward, $N = 20$, $50$ seizures & MF & 0.59 & 0.48 & 0.37 & 0.62 & 1.57 & 1.94 & 0.995 & 0.983 \\
                                          & FC & 0.94 & 0.93 & 0.86 & 0.95 & 0.77 & 1.77 & 0.997 & 0.989 \\
    \addlinespace
    feed-forward, $N = 40$, $50$ seizures & MF & 0.77 & 0.37 & 0.46 & 0.80 & 0.95 & 2.80 & 0.973 & 0.954 \\
                                          & FC & 0.95 & 0.79 & 0.82 & 0.96 & 0.57 & 2.71 & 0.978 & 0.970 \\
    \addlinespace
    three networks, $50$ seizures         & MF & 0.90 & 0.53 & 0.38 & 0.94 & 0.37 & 4.08 & 0.982 & 0.967 \\
                                          & FC & 0.97 & 0.86 & 0.64 & 0.99 & 0.25 & 4.06 & 0.982 & 0.978 \\
    \addlinespace
    three networks, $100$ seizures        & MF & 0.87 & 0.46 & 0.38 & 0.91 & 0.43 & 3.19 & 0.955 & 0.950 \\
                                          & FC & 0.97 & 0.85 & 0.67 & 0.99 & 0.29 & 3.13 & 0.958 & 0.957 \\
    \addlinespace
    three networks, $200$ seizures        & MF & 0.84 & 0.46 & 0.31 & 0.88 & 0.55 & 2.36 & 0.990 & 0.980 \\
                                          & FC & 0.96 & 0.90 & 0.69 & 0.97 & 0.38 & 2.32 & 0.989 & 0.984 \\
    \bottomrule
  \end{tabular}
\end{table}

\begin{figure}[htbp]
  \centering
  \includegraphics[width=\textwidth]{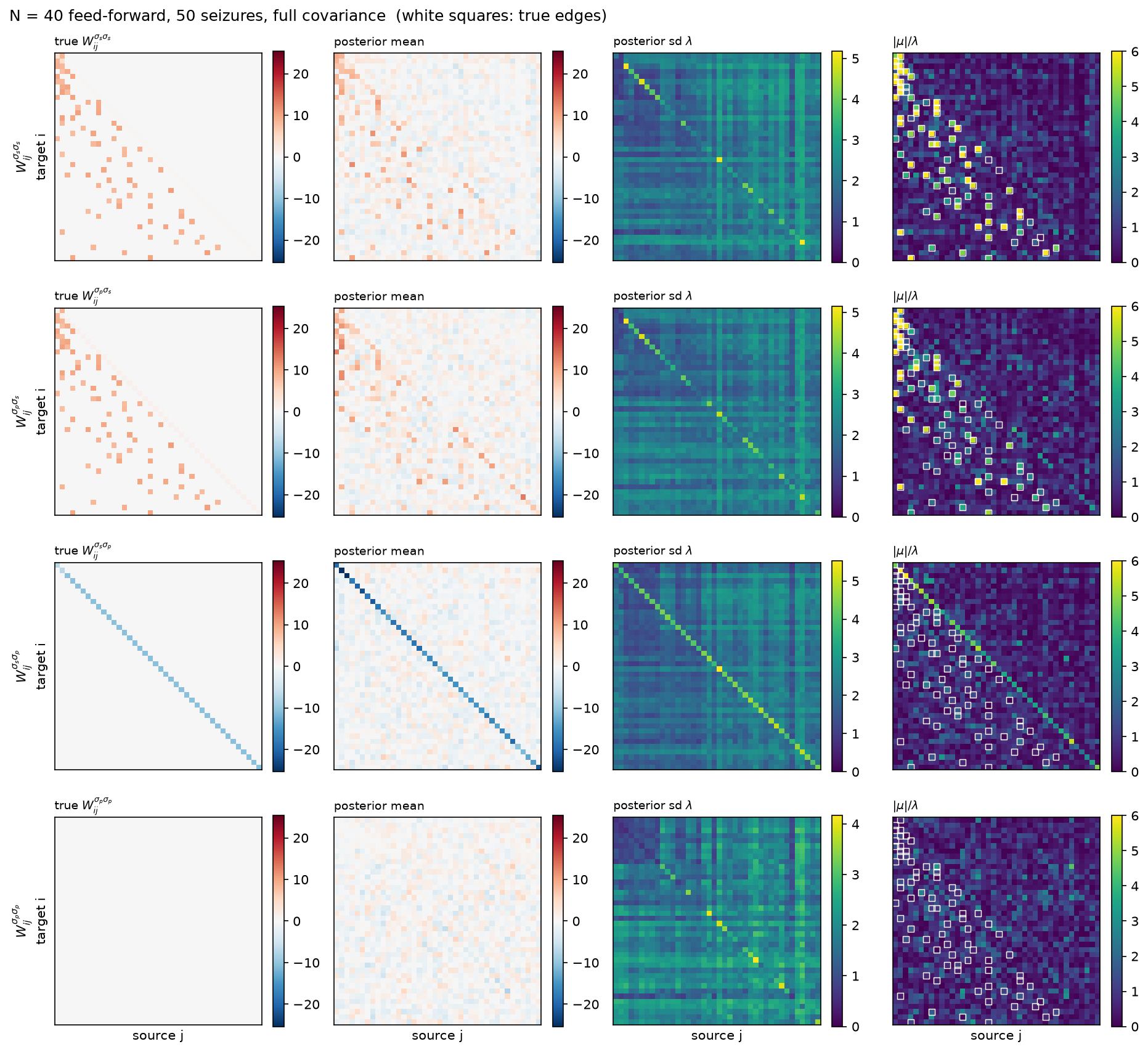}
  \caption{Full-covariance inversion of the feed-forward network, $N = 40$, $50$ seizures.
  Rows: the coupling blocks $W^{\sigma_s\sigma_s}$, $W^{\sigma_p\sigma_s}$,
  $W^{\sigma_s\sigma_p}$ and $W^{\sigma_p\sigma_p}$, with target channel $i$ on the vertical and
  source $j$ on the horizontal axis. Columns: the true couplings, the posterior mean
  $\bm{\mu}$, the marginal posterior standard deviation $\lambda = \sqrt{[\bm{C}_{i}]_{kk}}$,
  and $|\mu|/\lambda$, with the true edges marked by white squares. The feed-forward
  structure is recovered in $W^{\sigma_s\sigma_s}$ and $W^{\sigma_p\sigma_s}$ and the negative
  self-couplings along the diagonal of $W^{\sigma_s\sigma_p}$; edges near the SOZ (upper left)
  have the largest $|\mu|/\lambda$. The standard deviations show stripes: a channel that is
  rarely in a given state provides little data as a target (row) or a source (column).}
  \label{fig:bayes_n40_blocks}
\end{figure}

\begin{figure}[htbp]
  \centering
  \includegraphics[width=\textwidth]{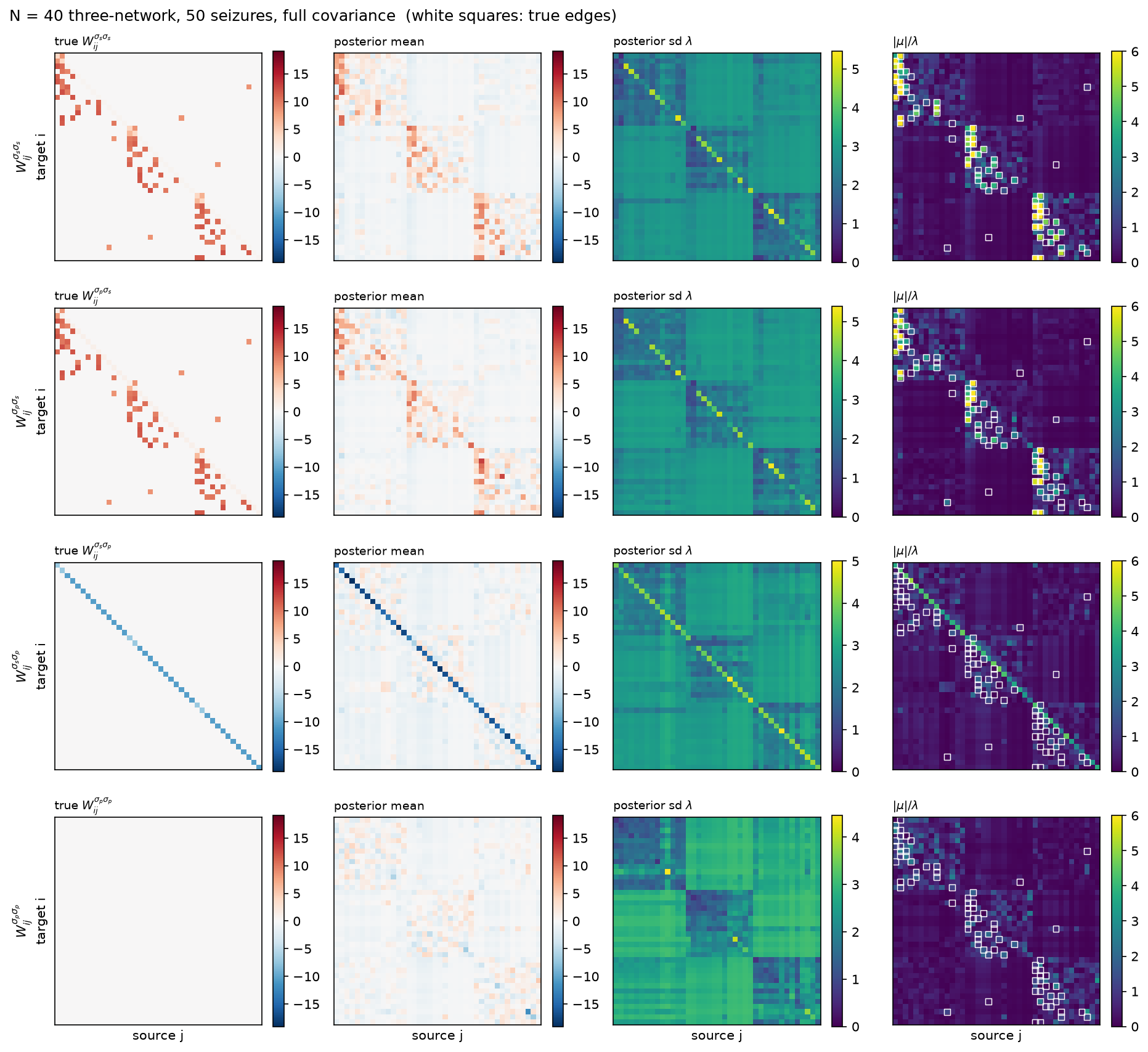}
  \caption{Full-covariance inversion of the three-network model, $N = 40$, $50$ seizures,
  shown as in Figure~\ref{fig:bayes_n40_blocks}. The three networks appear as diagonal
  blocks, recovered in the posterior mean and with small posterior standard deviations;
  couplings between networks keep standard deviations close to the prior value of $3.2$, and
  the six weak cross-links (white squares outside the blocks) are not distinguishable from
  zero.}
  \label{fig:bayes_three_blocks}
\end{figure}

\clearpage
\section{Simulation figures}
\label{app:simulation}

\begin{figure}[hbp]
  \centering
  \includegraphics[width=\textwidth]{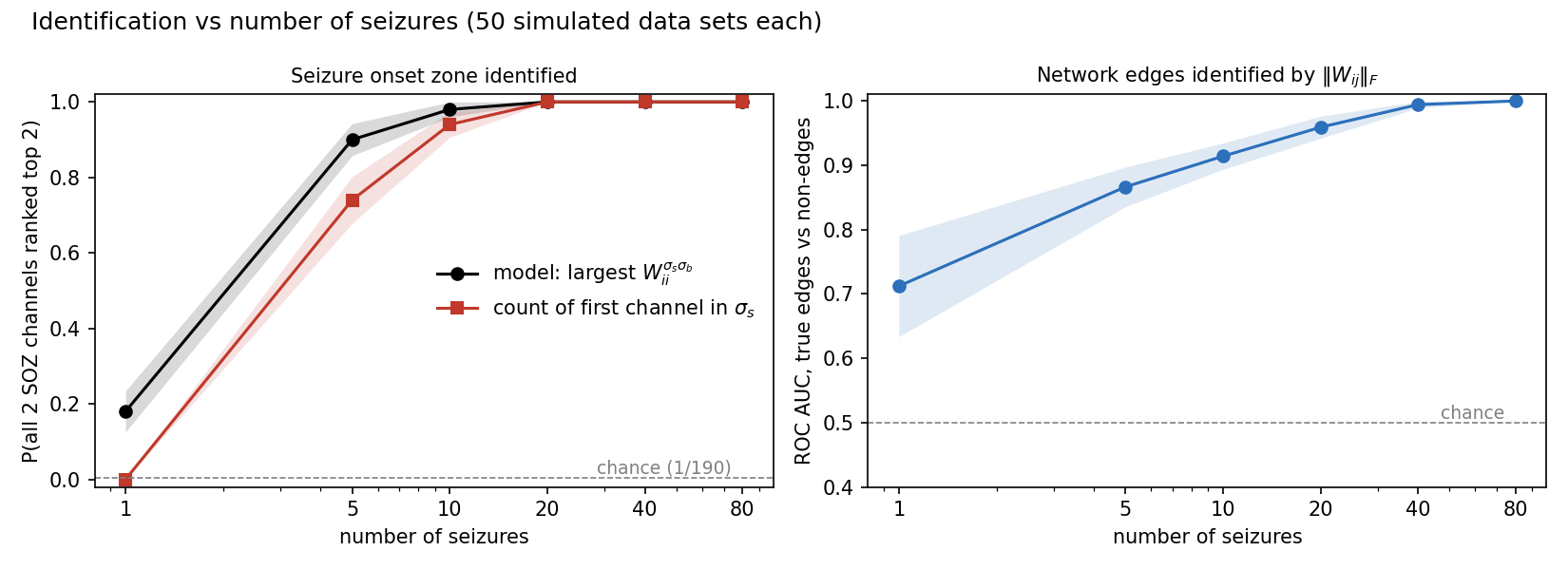}\\[1ex]
  \includegraphics[width=0.62\textwidth]{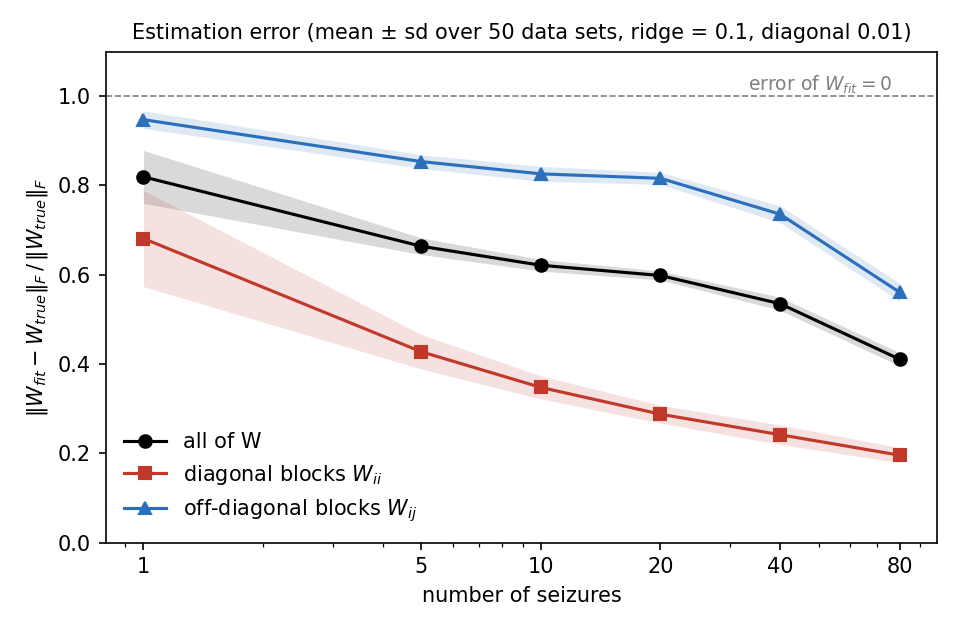}
  \caption{Feed-forward network, $N = 20$, recovery against the number of seizures
  ($50$ data sets each). Top left: probability that the two channels with the largest
  $W_{ii}^{\sigma_s\sigma_b}$ are exactly the SOZ (black), compared with counting the first
  channel to enter $\sigma_s$ (red). Top right: ROC AUC of $\|W_{ij}\|_F$ for true edges
  against non-edges. Bottom: relative estimation error of all of $W$, of the diagonal
  blocks and of the off-diagonal blocks (mean $\pm$ sd).}
  \label{fig:N20_ident}
\end{figure}

\begin{figure}[hbp]
  \centering
  \includegraphics[width=0.9\textwidth]{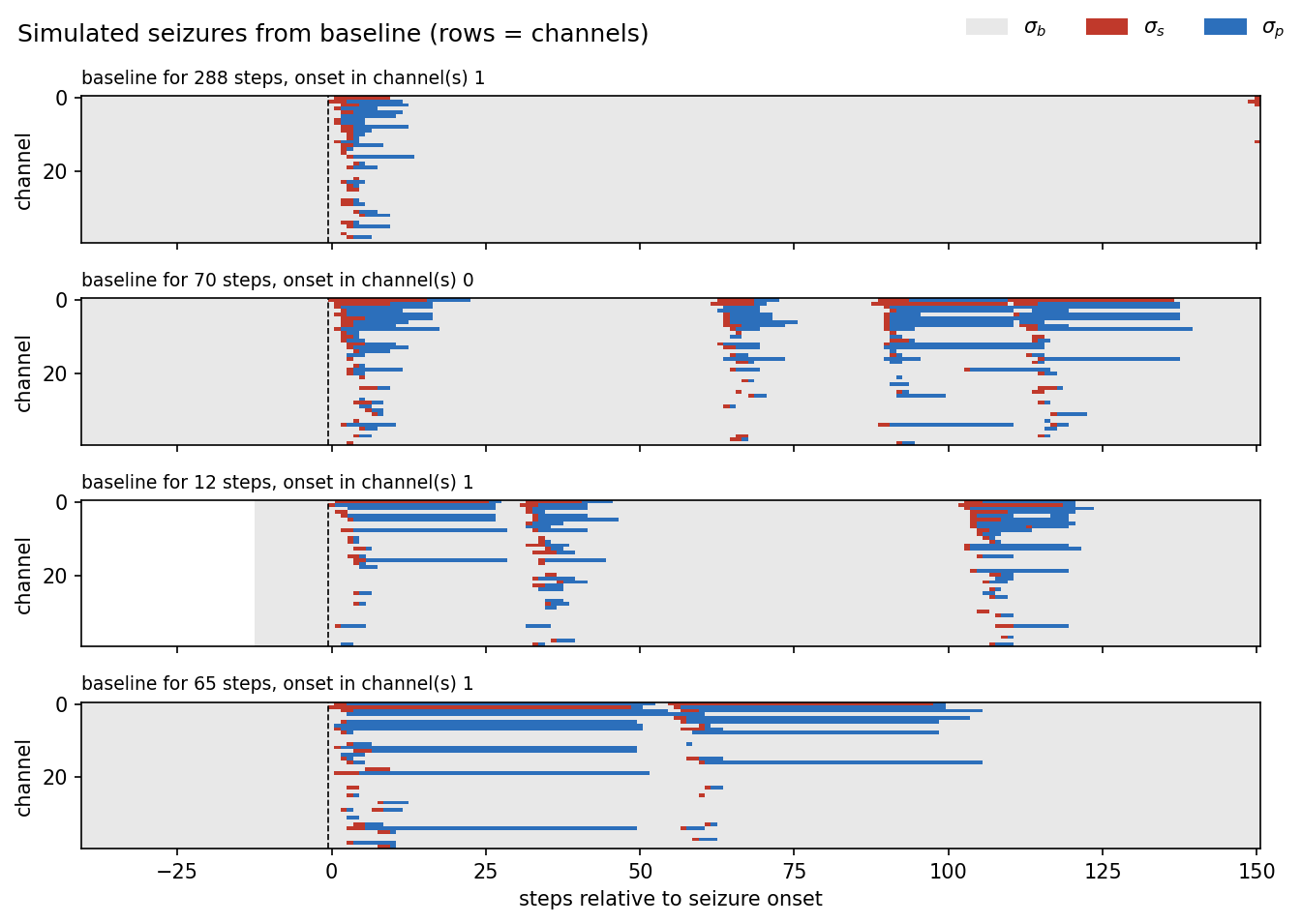}
  \caption{Feed-forward network, $N = 40$. Four simulated recordings, shown as in
  Figure~\ref{fig:N20_rasters}.}
  \label{fig:N40_rasters}
\end{figure}

\begin{figure}[hbp]
  \centering
  \includegraphics[width=\textwidth]{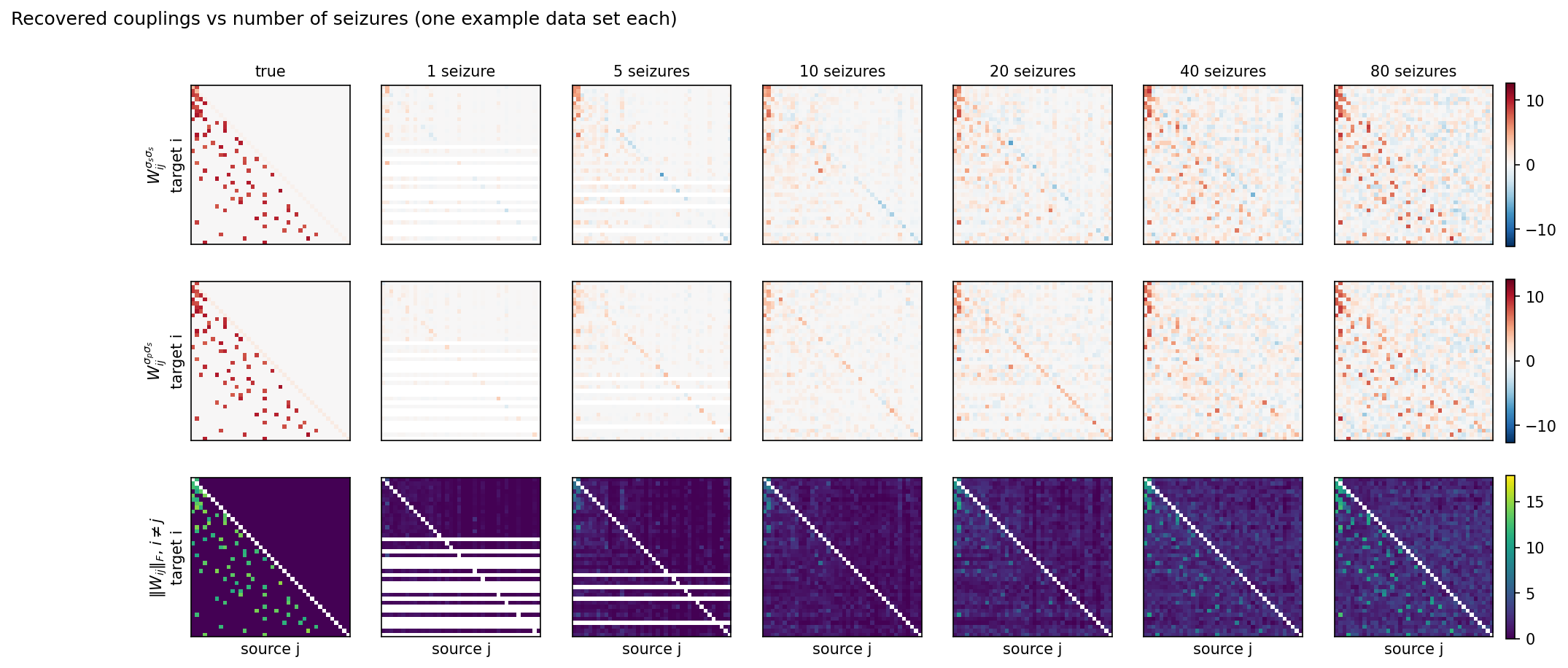}
  \caption{Feed-forward network, $N = 40$. True and fitted couplings against the number
  of seizures, shown as in Figure~\ref{fig:N20_maps}.}
  \label{fig:N40_maps}
\end{figure}

\begin{figure}[hbp]
  \centering
  \includegraphics[width=\textwidth]{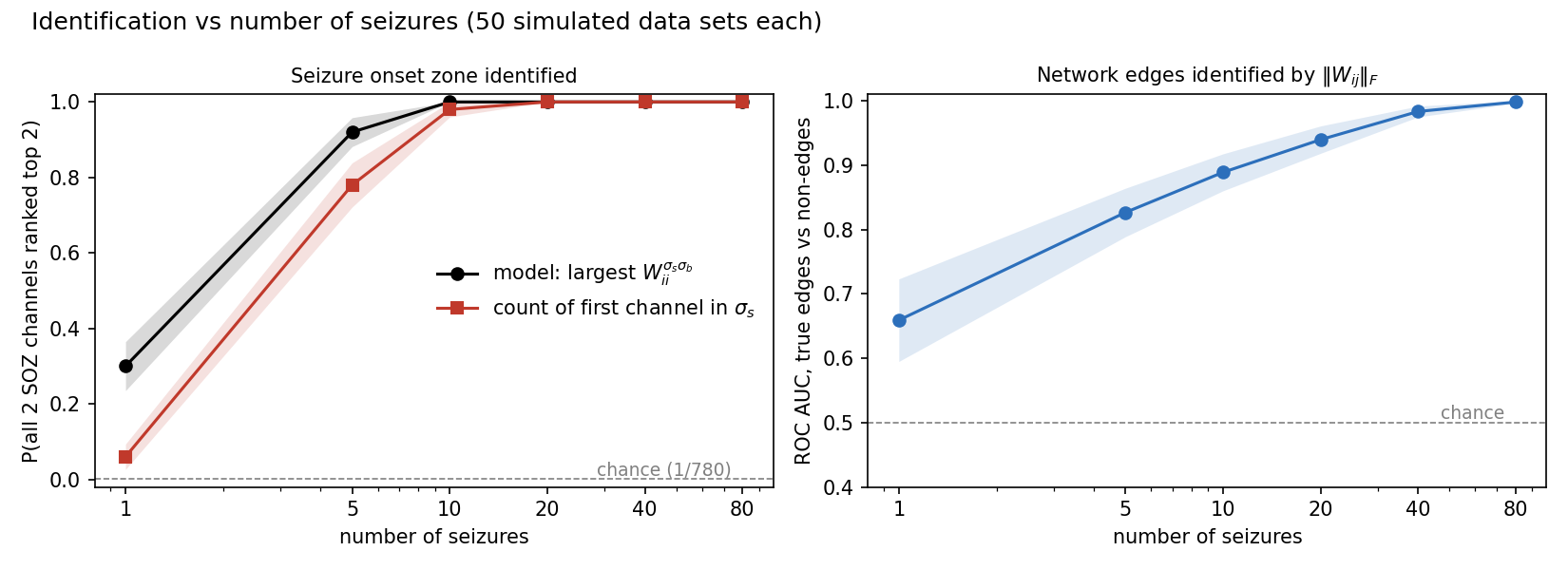}\\[1ex]
  \includegraphics[width=0.62\textwidth]{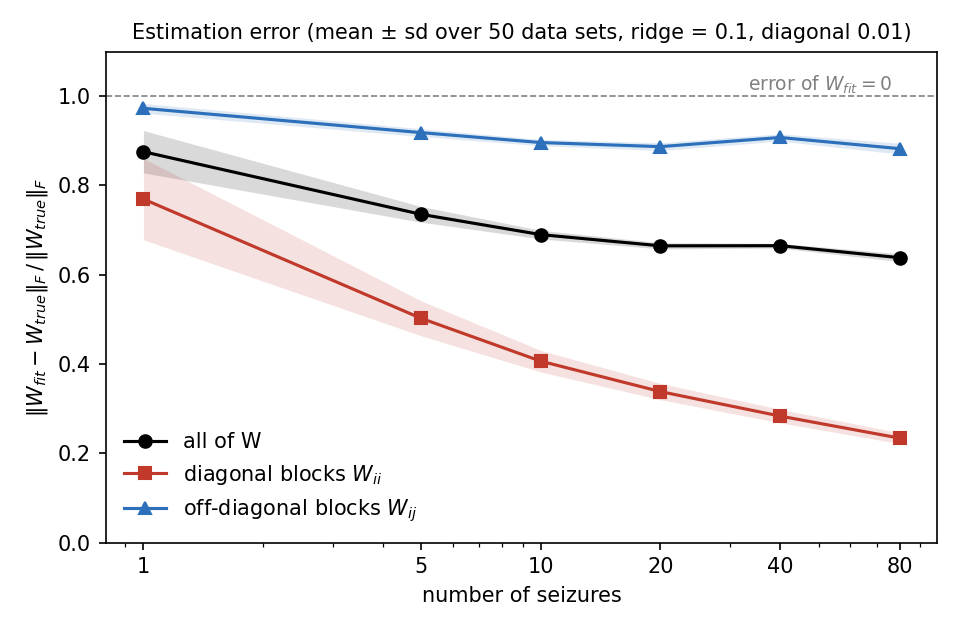}
  \caption{Feed-forward network, $N = 40$. SOZ identification, edge recovery and
  estimation error against the number of seizures, shown as in
  Figure~\ref{fig:N20_ident}. The SOZ is identified from $10$ seizures onwards. The
  off-diagonal error stays between $0.88$ and $0.97$, yet the edges are increasingly
  well ranked ($\mathrm{AUC} = 1.00$ at $80$ seizures): the couplings are found but
  shrunk by the prior.}
  \label{fig:N40_ident}
\end{figure}

\begin{figure}[hbp]
  \centering
  \includegraphics[width=0.9\textwidth]{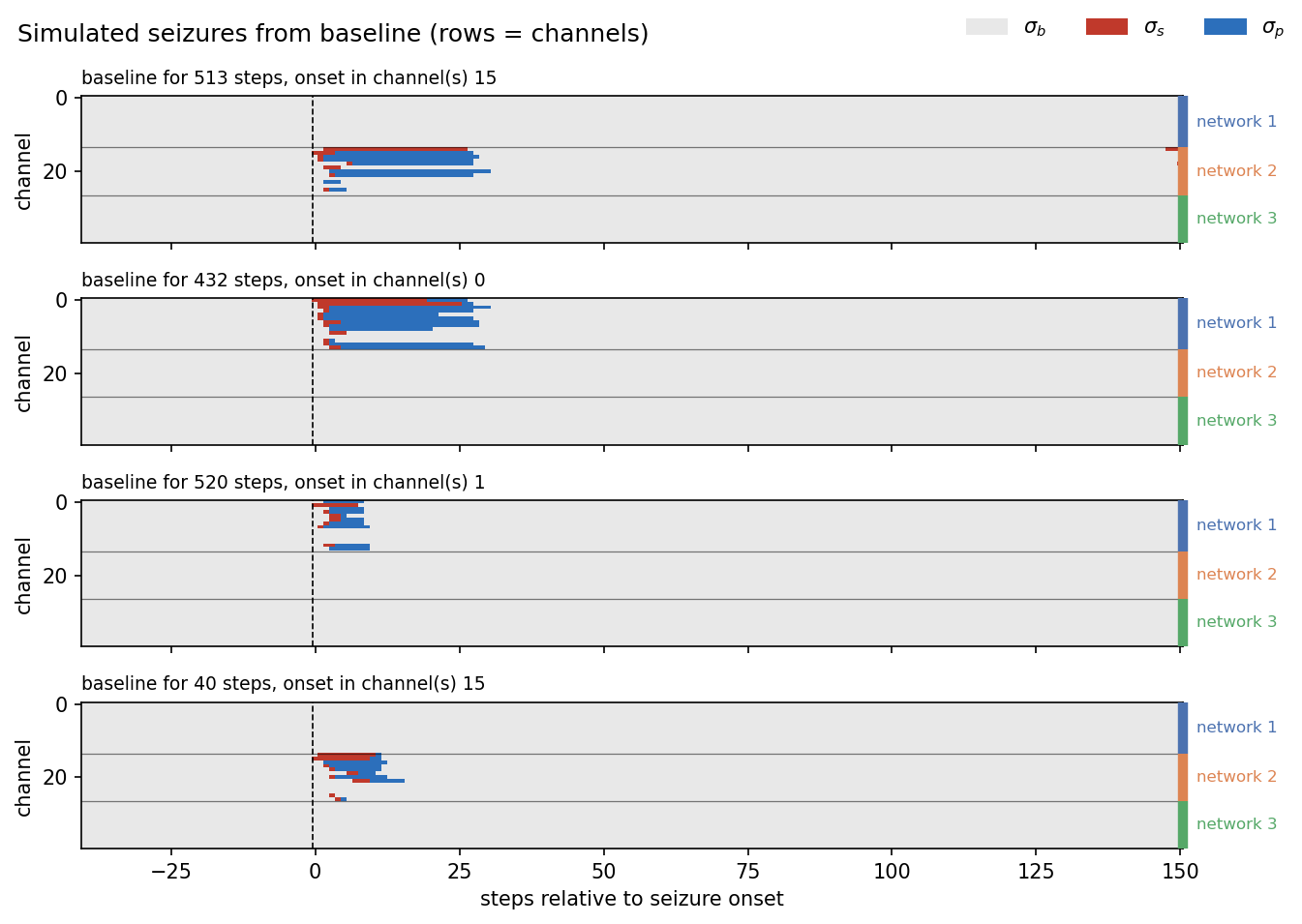}
  \caption{Three networks, $N = 40$. Four simulated recordings, shown as in
  Figure~\ref{fig:N20_rasters}. The coloured bars mark the three networks, each with
  its own SOZ at channels 0--1, 14--15 and 27--28. Most seizures stay inside the
  network where they start.}
  \label{fig:N40_3_rasters}
\end{figure}

\begin{figure}[hbp]
  \centering
  \includegraphics[width=\textwidth]{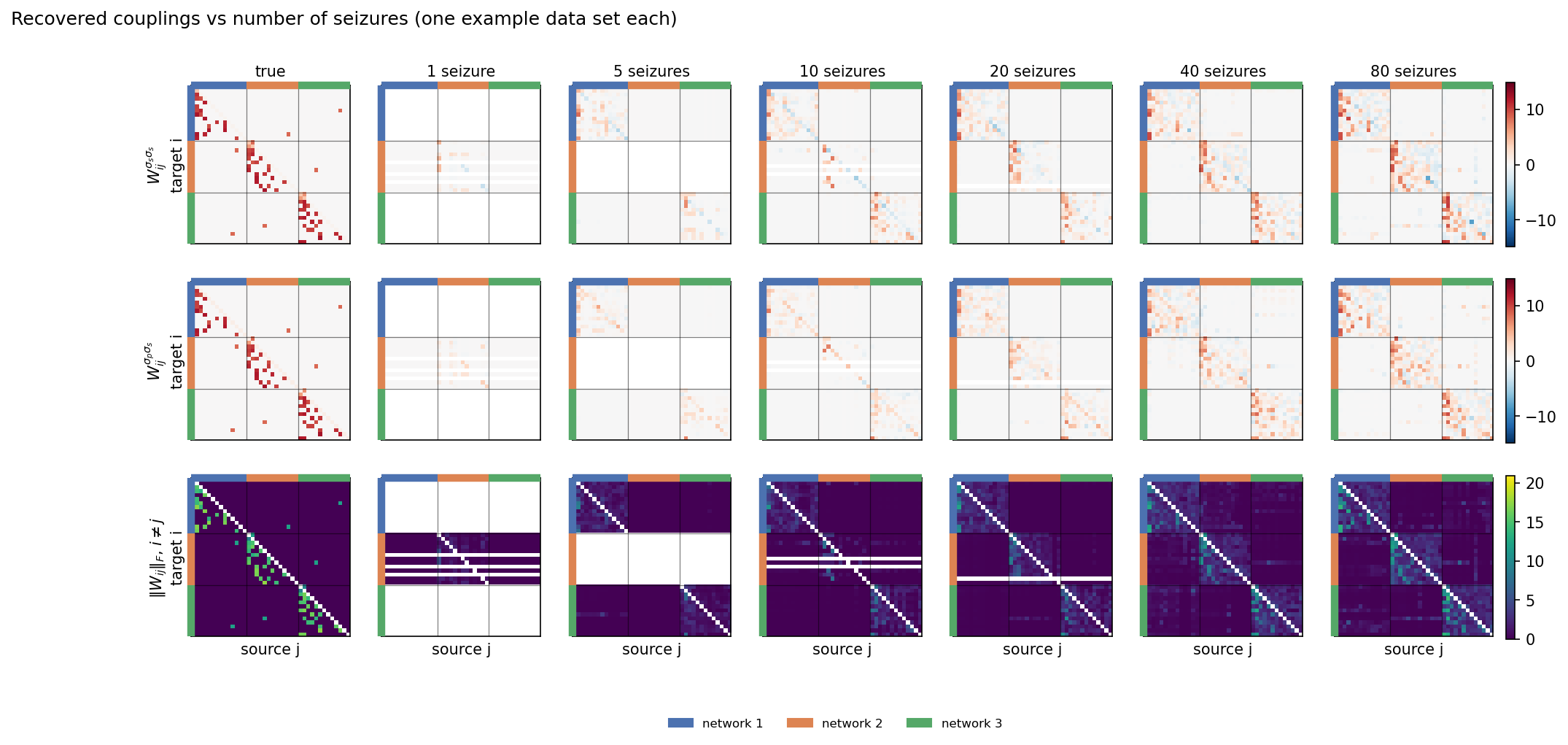}
  \caption{Three networks, $N = 40$. True and fitted couplings against the number of
  seizures, shown as in Figure~\ref{fig:N20_maps}. The block structure of the three
  networks emerges first; the six weak cross-links between networks are recovered
  last and only partly visible at $80$ seizures.}
  \label{fig:N40_3_maps}
\end{figure}

\begin{figure}[hbp]
  \centering
  \includegraphics[width=\textwidth]{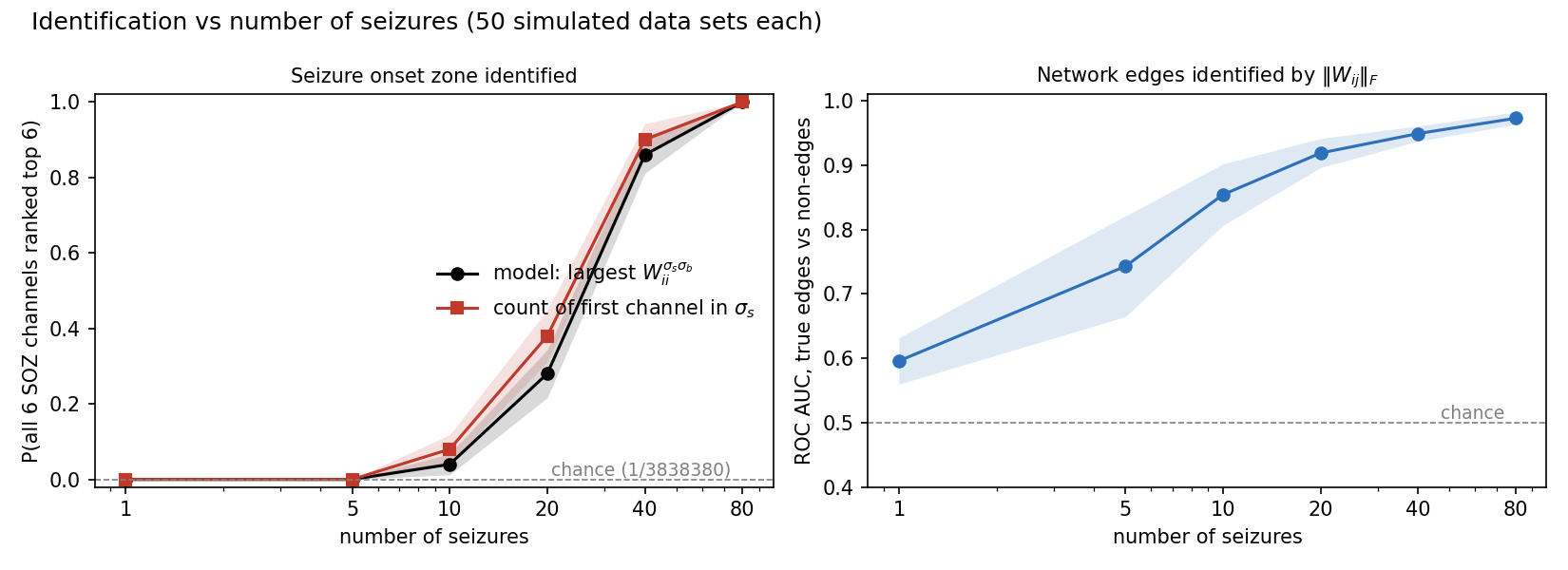}\\[1ex]
  \includegraphics[width=0.62\textwidth]{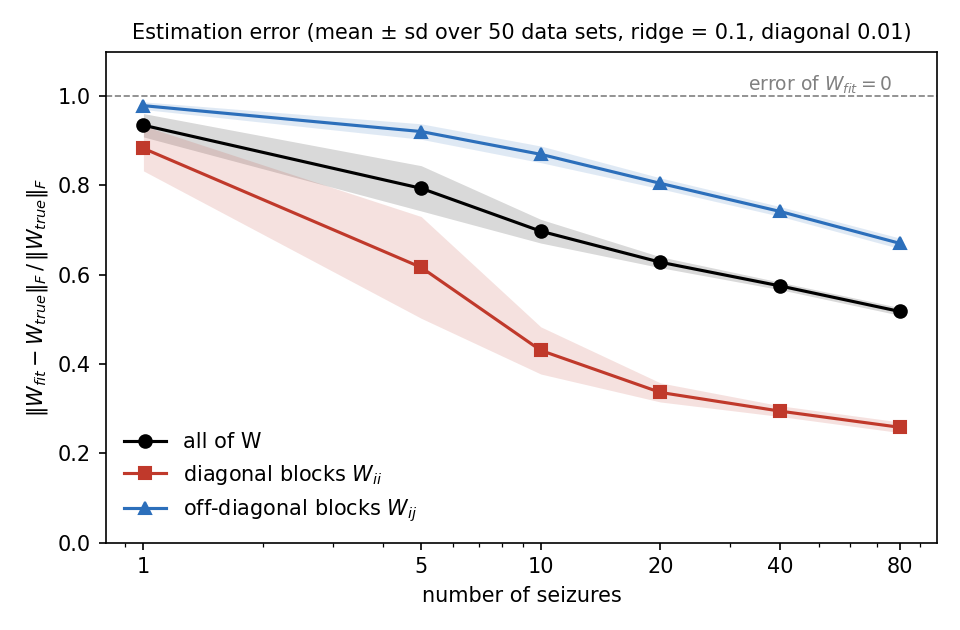}
  \caption{Three networks, $N = 40$. SOZ identification (all six SOZ channels ranked
  on top), edge recovery and estimation error against the number of seizures, shown as
  in Figure~\ref{fig:N20_ident}. Since each seizure reveals only one SOZ, about $40$
  seizures are needed before all three are identified, and the model performs about as
  well as counting first onsets. Edge recovery reaches $\mathrm{AUC} = 0.97$ at $80$
  seizures.}
  \label{fig:N40_3_ident}
\end{figure}

\begin{figure}[hbp]
  \centering
  \includegraphics[width=0.75\textwidth]{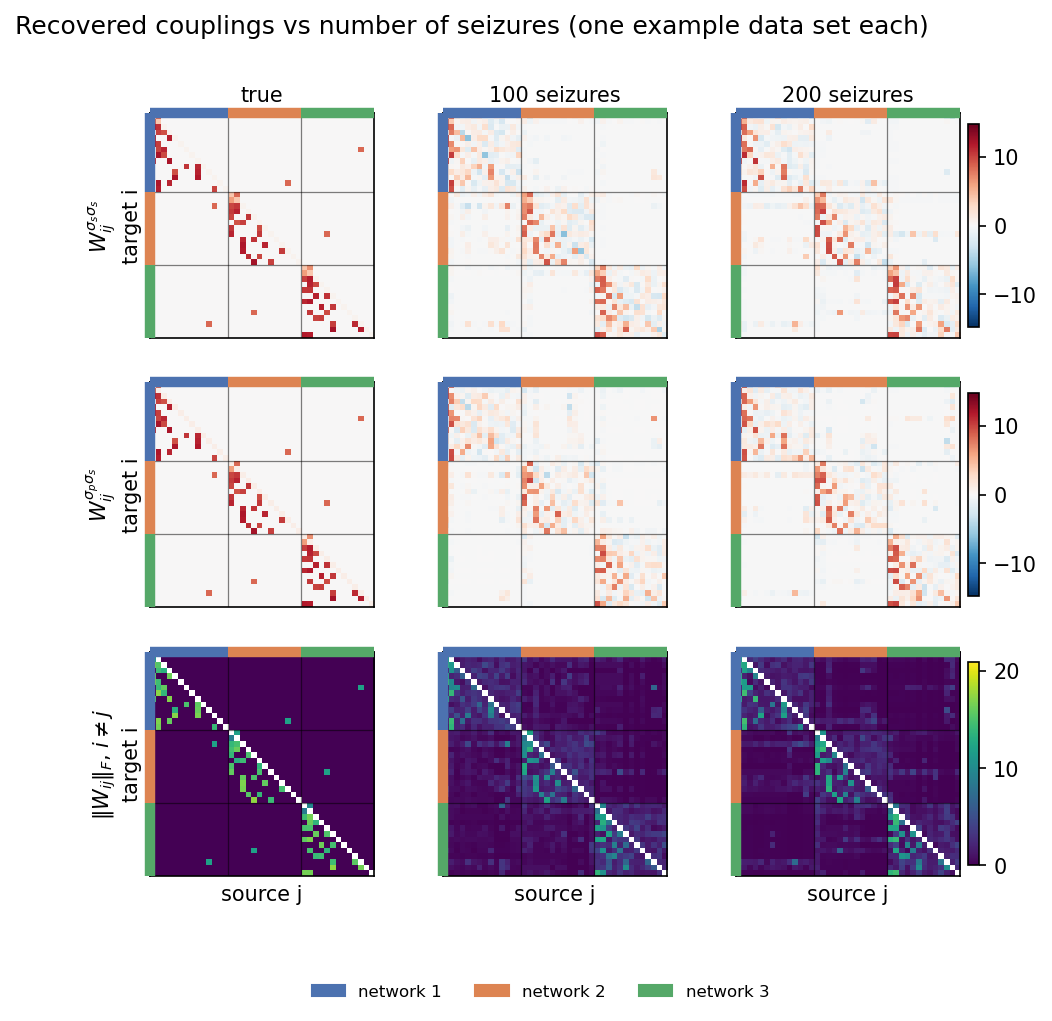}
  \caption{Three networks, $N = 40$, with $100$ and $200$ seizures. True couplings
  (left) and one fitted example for each number of seizures, shown as in
  Figure~\ref{fig:N20_maps}. With $200$ seizures several of the six weak cross-links
  between networks appear outside the diagonal blocks (cross-link AUC $0.89$, against
  $0.68$ at $80$ seizures).}
  \label{fig:N40_3_maps_long}
\end{figure}

Recovery of the simulated networks of Section~\ref{sec:simulation}: the feed-forward
network with $N = 20$ (Figure~\ref{fig:N20_ident}), the feed-forward network with
$N = 40$ (Figures~\ref{fig:N40_rasters}--\ref{fig:N40_ident}) and the network of three
sub-networks with $N = 40$ (Figures~\ref{fig:N40_3_rasters}--\ref{fig:N40_3_maps_long}).

\clearpage
\section{Fitted networks of patients B and C}
\label{app:patients}

Fitted networks of patients B and C (Section~\ref{sec:empirical}), shown as in
Figures~\ref{fig:A_levels} and~\ref{fig:A_graph} for patient A.

\begin{figure}[hbp]
  \centering
  \includegraphics[width=\textwidth]{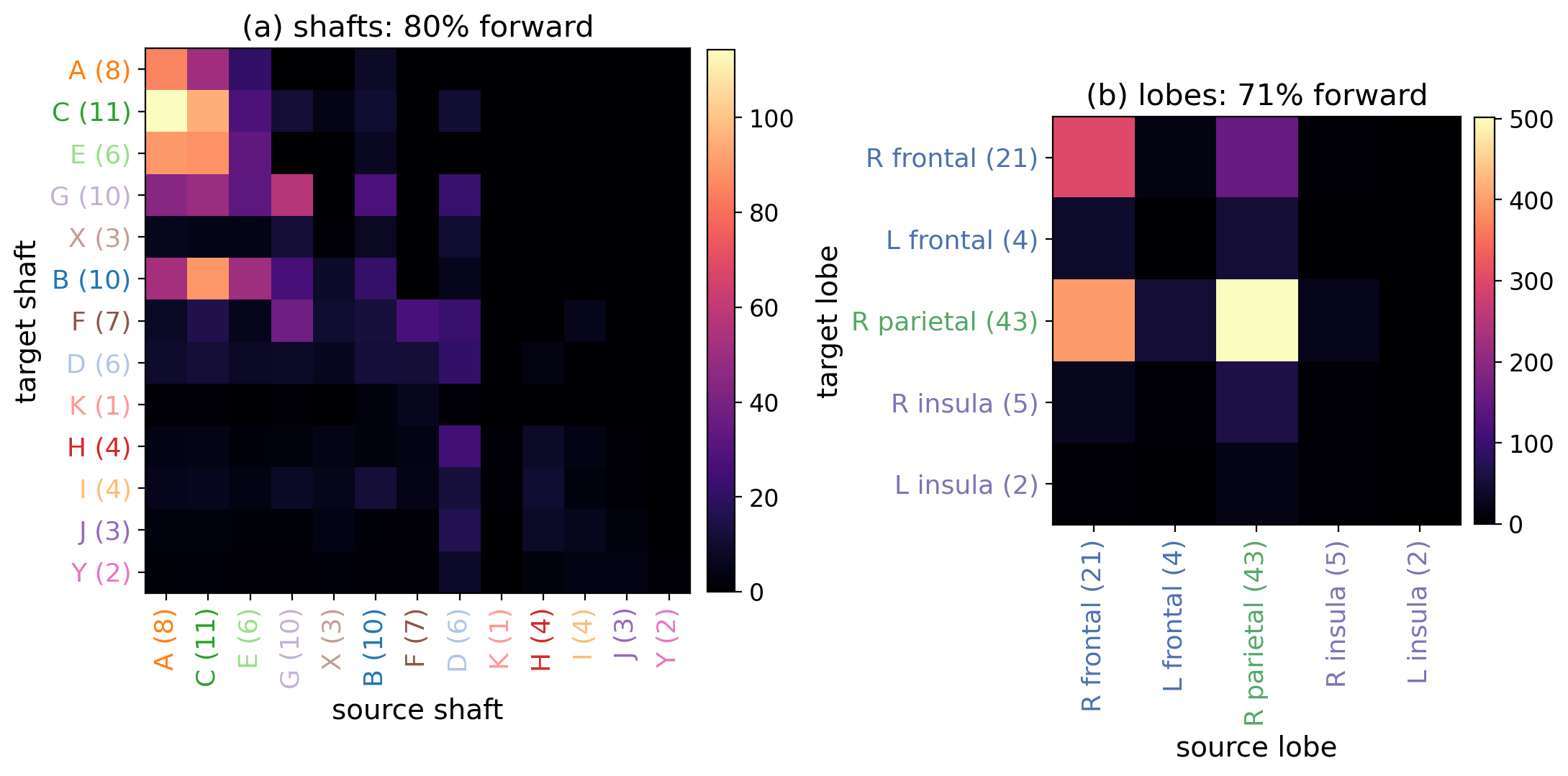}
  \caption{Patient B, feed-forward fit ($75$ channels, $19$ seizures). Summed coupling between
  (a) electrode shafts and (b) lobes, shown as in Figure~\ref{fig:A_levels}. Lobes are
  labelled by hemisphere (L/R).}
  \label{fig:B_levels}
\end{figure}

\begin{figure}[hbp]
  \centering
  \includegraphics[width=\textwidth]{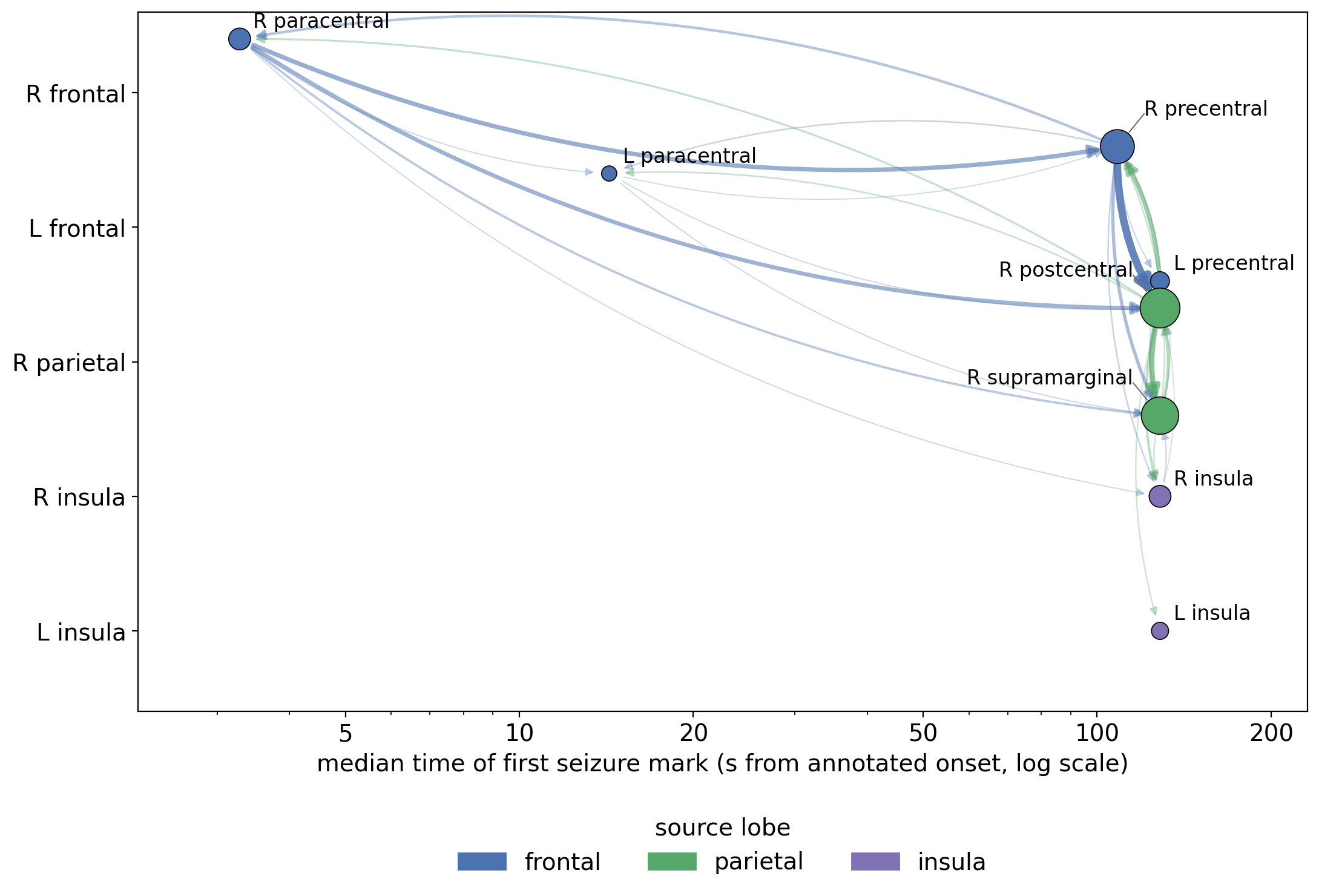}
  \caption{Patient B, the $30$ strongest couplings between regions, shown as in
  Figure~\ref{fig:A_graph}. Lobes and regions are labelled by hemisphere (L/R).}
  \label{fig:B_graph}
\end{figure}

\begin{figure}[hbp]
  \centering
  \includegraphics[width=\textwidth]{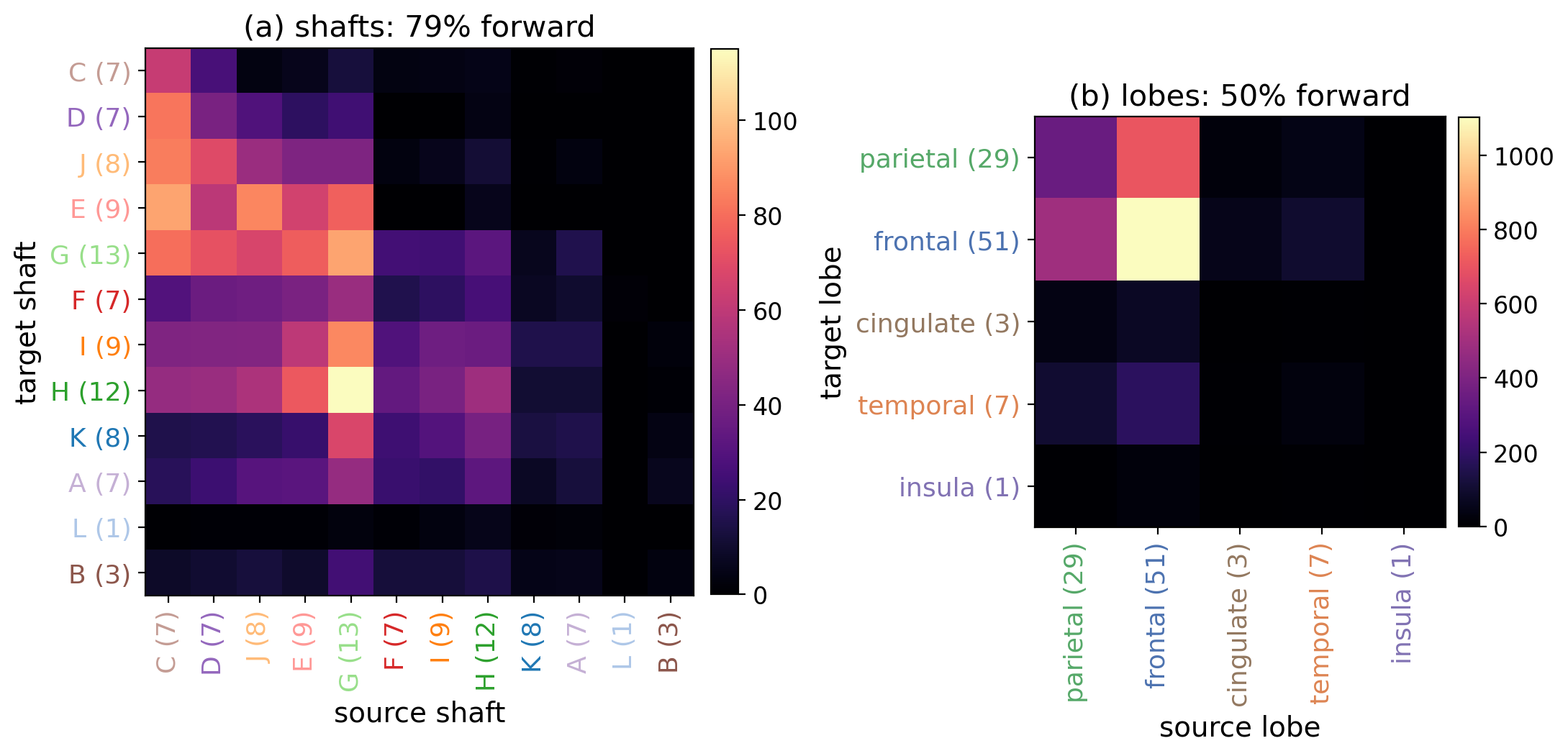}
  \caption{Patient C, feed-forward fit ($91$ channels, $7$ seizures). Summed coupling between
  (a) electrode shafts and (b) lobes, shown as in Figure~\ref{fig:A_levels}.}
  \label{fig:C_levels}
\end{figure}

\begin{figure}[hbp]
  \centering
  \includegraphics[width=\textwidth]{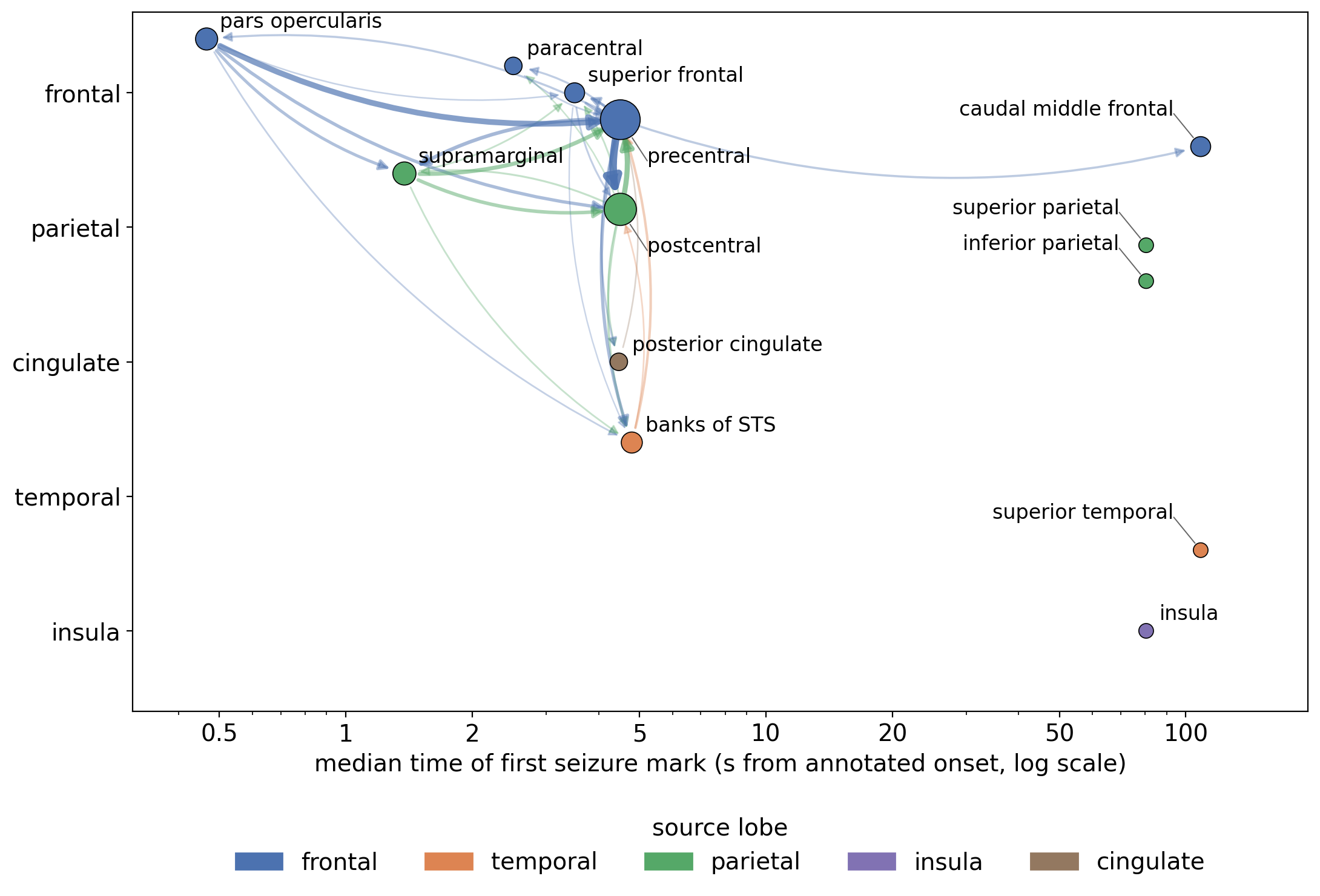}
  \caption{Patient C, the $30$ strongest couplings between regions, shown as in
  Figure~\ref{fig:A_graph}.}
  \label{fig:C_graph}
\end{figure}

\end{document}